\documentclass[11pt]{article}
\usepackage[T1]{fontenc}
\usepackage[margin=1in]{geometry}

\usepackage{graphicx} 
\usepackage{newunicodechar}
  \newunicodechar{ℓ}{\ensuremath{\ell}}
  \newunicodechar{√}{\ensuremath{\surd}}

\author{
  Shunhua Jiang\thanks{Shunhua Jiang is supported by the ETH Institute for Theoretical Studies (ETH-ITS), which is made possible by the generous support of the Walter Haefner Foundation and Dr. Max Rössler.} \\
  \small ETH-ITS \\ 
  \small \texttt{shunhua.jiang@eth-its.ethz.ch}
  \and
    Rasmus Kyng\thanks{The research leading to these results has received funding from the starting grant “A New Paradigm for Flow and Cut Algorithms” (no. TMSGI2 218022).} \\
  \small ETH Zurich \\
  \small \texttt{kyng@inf.ethz.ch}
  \and
  Gernot Z\"ocklein\footnotemark[1] \\
  \small ETH Zurich \\
  \small \texttt{gernot.zoecklein@inf.ethz.ch}
}
\date{\today}

\usepackage{enumitem}
\usepackage{graphicx}
\usepackage{fancybox}
\usepackage{comment}
\usepackage{xcolor}
\usepackage{nameref}
\usepackage{bbm}
\usepackage{lmodern, tikz}
\usetikzlibrary{arrows.meta,calc,positioning}

\definecolor{ForestGreen}{rgb}{0.1333,0.5451,0.1333}
\definecolor{DarkRed}{rgb}{0.8,0,0}
\definecolor{Red}{rgb}{1,0,0}
\definecolor{ink}{HTML}{233647}
\definecolor{terminalblue}{HTML}{23628C}
\definecolor{exposeorange}{HTML}{CF5C22}
\definecolor{weakgray}{HTML}{CAD1D8}
\usepackage[linktocpage=true,
colorlinks,
linkcolor=ForestGreen,citecolor=ForestGreen,
bookmarks,bookmarksopen,bookmarksnumbered]
{hyperref}

\usepackage{amsmath}
\usepackage{amssymb}
\usepackage{amsthm}
\usepackage{mathtools}
\usepackage{bm}

\usepackage{algorithm}
\usepackage[noend]{algpseudocode}

\usepackage{subfig}

\usepackage{thm-restate}

\usepackage{float}
\usepackage{cleveref}

\def\setof#1{\left\{#1  \right\}}

\renewcommand{\Pr}{\operatorname{Pr}}

\def\abs#1{\left|#1  \right|}

\def\norm#1{\left\| #1 \right\|}

\newcommand{\RQ}{\mathsf{RQ}}

\newcommand{\ip}[2]{\left\langle #1, #2 \right\rangle}

\def\cL{\mathcal{L}}

\newcommand\veczero{\boldsymbol{0}}
\newcommand\vecone{\boldsymbol{1}}

\newcommand\poly{\;\textnormal{poly}}

\newcommand\R{\mathbb{R}}

\newcommand{\E}[1]{\mathop{{}\mathbb{E}}\left[#1\right]}

\DeclareMathOperator*{\argmin}{arg\,min}

\DeclareMathOperator*{\diag}{diag}

\DeclareMathOperator*{\im}{im}

\renewcommand{\hat}{\widehat}
\renewcommand{\tilde}{\widetilde}

\newcommand{\Otil}{\tilde{O}}

\renewcommand{\epsilon}{\ensuremath\varepsilon}

\renewcommand{\phi}{\ensuremath{\varphi}}

\newcommand{\gernot}[1]{{ \textbf{\color{purple} Gernot: #1}}}

\renewcommand\AA{\boldsymbol{\mathit{{A}}}}

\newcommand\GG{\boldsymbol{\mathit{{G}}}}
\newcommand\HH{\boldsymbol{\mathit{{H}}}}
\newcommand\II{\boldsymbol{\mathit{{I}}}}

\newcommand\MM{\boldsymbol{\mathit{{M}}}}

\newcommand\PP{\boldsymbol{\mathit{{P}}}}
\newcommand\QQ{\boldsymbol{\mathit{{Q}}}}

\renewcommand\SS{\boldsymbol{\mathit{{S}}}}

\newcommand\XX{\boldsymbol{\mathit{{X}}}}

\renewcommand\aa{\boldsymbol{\mathit{a}}}
\newcommand\bb{\boldsymbol{\mathit{b}}}
\newcommand\cc{\boldsymbol{\mathit{c}}}
\newcommand\dd{\boldsymbol{\mathit{d}}}
\newcommand\ee{\boldsymbol{\mathit{e}}}

\renewcommand\gg{\boldsymbol{\mathit{g}}}
\newcommand\hh{\boldsymbol{\mathit{h}}}

\newcommand\rr{\boldsymbol{\mathit{r}}}
\renewcommand\ss{\boldsymbol{\mathit{s}}}

\newcommand\uu{\boldsymbol{\mathit{u}}}
\newcommand\vv{\boldsymbol{\mathit{v}}}

\newcommand\xx{\boldsymbol{\mathit{x}}}
\newcommand\yy{\boldsymbol{\mathit{y}}}
\newcommand\zz{\boldsymbol{\mathit{z}}}

\makeatletter
\@ifundefined{newcounteralias}{}{%
  \renewcommand\thmt@autorefsetup{%
    \@xa\def\csname\thmt@envname autorefname\@xa\endcsname\@xa{\thmt@thmname}%
  }%
}
\makeatother

\newtheorem{theorem}{Theorem}[section]

\newtheorem{lemma}[theorem]{Lemma}
\newtheorem{claim}[theorem]{Claim}
\crefname{claim}{claim}{claims}
\Crefname{claim}{Claim}{Claims}
\newtheorem{remark}[theorem]{Remark}

\newtheorem{definition}[theorem]{Definition}

\newtheorem*{theorem*}{Theorem}

\newtheorem*{corollary*}{Corollary}
\newtheorem*{conjecture*}{Conjecture}
\newtheorem*{lemma*}{Lemma}
\newtheorem*{thm*}{Theorem}
\newtheorem*{prop*}{Proposition}
\newtheorem*{obs*}{Observation}
\newtheorem*{definition*}{Definition}

\newtheorem*{remark*}{Remark}
\newtheorem*{rec*}{Recommendation}

\usepackage[backend=biber, isbn=false, style=alphabetic, backref=true, doi=true, url=false, eprint=false, maxcitenames=10, mincitenames=3, maxbibnames=10, minbibnames=6, minalphanames=3, maxalphanames=5, defernumbers=true]{biblatex}
\usepackage{caption}
\title{Solving Linear Programs in Truly Matrix Multiplication Time}

\begin{document}

\maketitle
\begin{abstract}
We show how to solve linear programs of the form $\min_{\AA \xx=\bb,\xx\ge0}\cc^\top \xx$ with $n$ variables and at most $n$ constraints to accuracy $\epsilon$ in $n^{\omega+o(1)}\log(1/\epsilon)$ expected time, where $\omega$ is the exponent of matrix multiplication. In particular, if $\omega=2$, our algorithm runs in time $n^{2+o(1)}\log(1/\epsilon)$. In contrast, the running time of the previously fastest algorithms~\cite{cohen2021solving,jiang2021faster} contains an additive term of order $n^{2+1/18}$, and thus does not match matrix multiplication time if $\omega < 2+1/18$.

Unlike previous fast algorithms, our algorithm is a long-step interior-point method with only $O(\log(n/\epsilon))$ iterations. In each iteration, we recenter by finding the fixed point of a nonlinear equation, which we compute in $\widetilde O(n^2)$ time using randomized coordinate mirror descent\footnote{This result was initially made public on Nov 2nd, 2026 (https://web.archive.org/web/20261129115631/https://sigact-stoc.github.io/stoc2027/)}.
\end{abstract}
\newpage

\tableofcontents
\newpage

\section{Introduction}
Linear programming (LP) is a central problem in optimization and theoretical computer science, with numerous applications in practice. In this paper, we consider linear programs in standard form with $n$ variables and $d \le n$ constraints, together with their duals:
\begin{equation}\label{eq:LP}
\begin{aligned}
  &\text{(Primal)}\qquad &&\min_{\mathclap{\xx \in \R^n}} \;\; \cc^{\top} \xx
  &&\qquad\text{s.t.} \quad \AA \xx = \bb, \; \xx \ge 0,\\
  &\text{(Dual)} &&\max_{\mathclap{\yy \in \R^d,\, \ss \in \R^n}} \;\; \bb^{\top} \yy
  &&\qquad\text{s.t.} \quad \AA^{\top} \yy + \ss = \cc, \; \ss \ge 0.
\end{aligned}
\end{equation}
Here $\AA \in \R^{d \times n}$, $\bb \in \R^d$, and $\cc \in \R^n$.

The fastest known algorithms for general dense LPs have been based on interior-point methods (IPMs), first introduced by Karmarkar~\cite{karmarkar1984new}. Karmarkar's original algorithm runs in $O^*(n^{3.5})$ time\footnote{
We use $O^*(\cdot)$ to hide $n^{o(1)}$ factors and $\poly\log(\frac{RW}{\epsilon})$ factors, where $\epsilon$ is an accuracy parameter and $R,W$ are problem-complexity parameters. All algorithms discussed here are weakly polynomial. It remains a major open problem whether there exist strongly polynomial algorithms for linear programming.}, and Vaidya~\cite{vaidya1989speeding} later improved this to $O^*(n^{2.5})$. 
This remained the best known bound for general dense LPs until the breakthrough by Cohen, Lee, and Song~\cite{cohen2021solving} that achieves a running time of $O^*(n^{\omega} + n^{2.5-\alpha/2} + n^{2+1/6})$, where $\omega$ is the exponent of fast matrix multiplication and $\alpha$ is its dual exponent. Van den Brand~\cite{b20} gave a deterministic algorithm with the same
running time, and Jiang, Song, Weinstein, and Zhang~\cite{jiang2021faster} further improved the running time to $O^*(n^{\omega} + n^{2.5-\alpha/2} + n^{2+1/18})$. 
Determining the true value of $\omega$ is a major open problem, and the only known lower bound is the trivial bound $\omega \geq 2$. Until recently, the best upper bound was $\omega \lesssim 2.37$ \cite{alman2025more}, and a very recent manuscript by OpenAI claims a dramatic improvement to $\omega \leq 2.25$ \cite{openai2026matrix}. 
The running times of the LP algorithms above match the current best known $\omega$, but a polynomial gap remains should $\omega$ be proved to be below $2 + 1/18$. 

In this paper, we close this gap and resolve the longstanding question about whether linear programming can be solved in truly matrix multiplication time. We show that general LPs can be solved in
$O^*(n^{\omega})$ time.

\begin{theorem}[Main result]\label{thm:main-intro}
Let $\AA \in \R^{d \times n}$ have full row rank, and let $\bb \in \R^d$ and $\cc \in \R^n$. Suppose that the feasible region $\{\xx \in \R^n : \AA \xx = \bb,\, \xx \ge 0\}$ is nonempty and that every feasible point satisfies $\norm{\xx}_\infty \le R$. Let $W := \max\{\max_{i,j} |A_{ij}|, \max_i |b_i|, \max_j |c_j|\}$. Then for every $\epsilon$, there is a randomized algorithm that returns
$\xx \ge 0$ satisfying
\[
  \cc^{\top} \xx \le \min_{\xx' \ge 0 :\, \AA \xx' = \bb} \cc^{\top} \xx' + \epsilon
  \qquad \text{and} \qquad
  \norm{\AA \xx - \bb}_1 \le \epsilon,
\]
in expected time
\[
  n^{\omega + o(1)} \cdot \log\left(\frac{RW}{\epsilon}\right).
\]
\end{theorem}
Perhaps surprisingly, Theorem~\ref{thm:main-intro} shows that for dense LPs, optimization comes at essentially no extra cost: up to $O^*(1)$ factors, solving a linear program takes no more time than the best known algorithms for solving a dense linear system.

\paragraph{Our Techniques.} 
Our algorithm is surprisingly simple and conceptually quite different from the previous fast LP algorithms of \cite{cohen2021solving,jiang2021faster}. Those algorithms are \emph{short-step IPMs}: Each iteration decreases the central path parameter $\tau$ by a factor of $1-\Theta(1/\sqrt{n})$, so these methods have $O^*(\sqrt{n})$ iterations. They crucially rely on the stability of short steps to efficiently maintain the primal and dual variables using dynamic data structures. Our algorithm is instead a \emph{long-step IPM}, closer in spirit to the IPMs used in practice: Each iteration decreases $\tau$ by a constant factor, so the algorithm only requires $O^*(1)$ iterations.

Because we take such long steps, the Newton steps used in short-step IPMs are no longer guaranteed to restore centrality. We develop a different recentering method with two main technical ingredients: (1) We re-parametrize the central path so that the next central point is characterized by a nonlinear fixed-point equation. (2) We solve this non-linear fixed-point equation very efficiently using \emph{coordinate mirror descent}, implemented using simple data structures. Each iteration therefore consists of two parts:
\begin{itemize}
\item Computing a single matrix inverse in $n^{\omega+o(1)}$ time to set up the nonlinear fixed-point equation.
\item Solving the fixed-point equation by coordinate mirror descent in $\widetilde O(n^2)$ expected time.\footnote{We use $\widetilde O(\cdot)$ to hide $\poly\log(n)$ factors.}
\end{itemize}
Without fast matrix multiplication, computing the inverse by Gaussian elimination gives an elementary algorithm with running time $\widetilde O(n^3)$. We believe the simplicity of our algorithm may also make it of practical interest.


\subsection{Additional Related Work}
\paragraph{Non-Linear Parametrization of the Central Path.} The specific parametrization we use for the central-path goes back at least to Smale's ICM lecture~\cite{smale2000algorithms}, which uses a non-linear smoothing to reformulate linear programming as a nonlinear equation. Kojima and Megiddo~\cite{KOJIMA1991135} subsequently showed its equivalence to a more standard notion of the central path. Related smoothing and continuation methods were developed by Chen and Harker~\cite{chenharker} and Kanzow~\cite{kanzowLP}, giving rise to what is now called the Chen--Harker--Kanzow--Smale smoothing function $\phi_{\tau}(x,s)=x+s-\sqrt{(x-s)^2+4\tau^2}$, whose nonlinearity also appears in our formulation, although in combination with an additional change of coordinates and normalization.

\paragraph{Mirror Descent.} We solve the fixed-point equation using mirror descent, first introduced by Nemirovski and Yudin~\cite{nemirovskij1983problem}, and further developed by Beck and Teboulle~\cite{beck2003mirror}. Mirror descent generalizes gradient descent by allowing the geometry of the updates to be specified through a convex regularizer. We use a regularizer adapted to our nonlinear equation and measure progress through its Bregman divergence. To obtain an efficient implementation, we combine this geometry with randomized coordinate updates and nonuniform sampling, following ideas from coordinate descent~\cite{coordinatedescent,RT16NSync}.

\paragraph{Other Related IPMs.}
Long-step IPMs, which decrease the centrality parameter by a constant factor
per iteration, have been studied since the early days of interior-point
methods. In classical long-step path-following
methods~\cite{gonzaga1991large,denhertog1992complexity}, each such decrease is
followed by a sequence of damped Newton steps that bring the iterate back close
to the central path. Their worst-case bound is $O(n\log(n/\epsilon))$ Newton
steps, a factor of $\sqrt{n}$ worse than short-step methods, even though long
steps perform much better in practice. A closely related line of work keeps
the iterates in a wide neighborhood of the central path, such as the one-sided
neighborhood $\{x_i s_i \geq \theta \cdot \xx^{\top}\ss/n \text{ for all } i\}$
of Kojima, Mizuno, and Yoshise~\cite{kojima1989primal}
(see also~\cite{wright1997primal}). This permits long steps, but again only
guarantees $O(n\log(n/\epsilon))$ iterations. Peng, Roos, and
Terlaky~\cite{peng2002self} narrowed this gap to
$O(\sqrt{n}\log n\log(n/\epsilon))$ iterations using self-regular barrier
functions, and Ai and Zhang~\cite{ai2005wide} obtained
$O(\sqrt{n}\log(n/\epsilon))$ iterations in a wide neighborhood. Practical
solvers, most notably those based on Mehrotra's predictor--corrector
method~\cite{mehrotra1992implementation}, likewise take aggressive steps and
typically converge in a few dozen iterations, although without matching
worst-case guarantees. Our algorithm is a long-step IPM in the classical
sense, as it decreases the centrality parameter by a constant factor and then
fully recenters. However, instead of using Newton steps, it recenters by
solving a nonlinear fixed-point equation, which is why only $O(\log(n/\epsilon))$
iterations are needed.

Iterative linear solvers, including preconditioned conjugate gradients (PCG) and other Krylov methods, have long been used to approximately solve the Newton systems in practical IPM implementations~\cite{freund1997qmr,chai2007preconditioning,gondzio2012matrixfree}. Our algorithm instead uses an iterative method to solve the nonlinear recentering problem after decreasing the centrality parameter by a constant.

Another line of recent research focuses on improving the standard $O^*(\sqrt{n})$ iteration bound for IPMs, including the $O^*(\sqrt{\mathrm{rank}})$-iteration IPM for general LPs~\cite{ls14}, and improved IPMs for graph problems with iteration bounds as low as $O^*(m^{1/3})$ \cite{madry2013navigating,madry2016computing,liu2020energy,kathuria2020unit,axiotis2020circulation}. These methods are all short-step IPMs and differ from the long-step IPM we study in this paper.


\section{Technical Overview}
In this section we provide an overview of our algorithm.
\subsection{Reducing a Long Step to a Fix Point Problem}
Standard interior-point methods for linear programming, including those underlying the fastest linear programming algorithms~\cite{jiang2021faster,cohen2021solving,LPleesidford,talldenseLP}, follow the \emph{central path}: the family of primal--dual pairs $(\xx,\yy,\ss)$ with 
\[
\AA \xx=\bb, ~~ \AA^\top \yy+\ss=\cc, ~~\xx,\ss>0 \text{ and } x_i s_i=\tau, ~\forall i \in [n],
\]
parametrized by $\tau>0$.\footnote{We denote the central path parameter by $\tau$ instead of the more common $\mu$, since we reserve $\mu$ for the strong monotonicity parameter.} On the central path the duality gap is $\xx^\top \ss=n\tau$, so a point with $\tau\le\epsilon/\poly(n)$ yields a highly accurate solution to the LP. By a standard reduction~\cite{yetoddmizuno}, one may assume an initial point close to the central path with $\tau=1$. The task of all such algorithms is then to  decrease $\tau$ geometrically, while keeping its iterates in a neighborhood of the central path.

The classical \emph{short-step} method keeps the iterate in an $\ell_2$ neighborhood of the central path, $\|\xx\circ \ss/\tau-\vecone\|_2\le\theta$ for a small constant $\theta$. Each iteration decreases the target to $\tau'=(1-\delta)\tau$ and then takes a single Newton step towards the new central point. A single Newton step is guaranteed to suffice when the current point lies in the region of quadratic convergence, i.e.\ in the $\ell_2$ neighborhood of the \emph{new} target. Decreasing $\tau$ by a factor $1-\delta$ shifts every normalized product $x_is_i/\tau'$ by about $\delta$, and hence shifts the normalized complementarity vector by about $\delta\sqrt n$ in $\ell_2$ norm. Staying inside the neighborhood therefore requires $\delta=O(1/\sqrt n)$, which gives $O(\sqrt n\log(n/\epsilon))$ iterations to reach $\epsilon$ accuracy. Each iteration requires a Newton step, i.e.\ the solution of a linear system in a matrix of the form $\AA \XX \SS^{-1}\AA^\top$. All previous fast LP algorithms build on this short-step framework with different centrality measures; for example,~\cite{cohen2021solving} uses a soft-max-type potential to control the coordinatewise complementarity errors in a larger $\ell_\infty$ neighborhood, but still takes short steps. These methods retain an $\widetilde O(\sqrt n)$ iteration count and make each iteration cheap on average through data structures that maintain inverses and projections. These fast data structures crucially exploit the \emph{$\ell_2$ stability} of short-step IPMs: when decreasing $\tau$ by a factor $1-\Theta(1/\sqrt n)$, the new central point $(\xx', \ss')$ satisfies
\[
 \norm{\frac{\xx'}{\xx}-\vecone}_2
 +\norm{\frac{\ss'}{\ss}-\vecone}_2
 \le \widetilde{O}(1).
\]
Hence, we can expect the coordinates to change slowly across iterations: Only $\widetilde{O}(1)$ coordinates can change by a constant factor. On the other hand, if all coordinates change, their relative changes can be only $\widetilde{O}(1/\sqrt n)$ on average.

We instead take longer steps while keeping the iterate in the wider $\ell_\infty$ neighborhood, $\|\xx\circ \ss/\tau-\vecone\|_\infty\le\theta$, and decrease the centrality parameter by a constant factor per iteration, from $\tau$ to roughly $0.9\tau$, so that our full algorithm performs only $O(\log(n/\epsilon))$ iterations. A single Newton step no longer guarantees recentering, since after such a decrease we may be far outside its region of rapid convergence. Instead, we exploit the following \emph{$\ell_1$ stability} of the central path. Let $(\xx',\ss')$ be the central point for the new target $\tau'=0.9\tau$. Then
\[
  \norm{\frac{\xx'}{\xx} + \frac{\ss'}{\ss}}_1 \le 2n.
\]
In other words, relative to the current point, the primal and dual variables have multiplicative ratios with total $\ell_1$ mass only $O(n)$. This gives a weaker form of stability across iterations: Individual coordinates may change by a factor as large as $\Theta(n)$, but only $O(1)$ of them can do so. On the other hand, if all coordinates change, they can change by only a factor of $O(1)$ on average. This $\ell_1$ stability essentially follows from orthogonality and has long been observed and used in the IPM literature, see e.g.~\cite{vavasis1996primaldual,dadush2024scaling}. Suppose that both $(\xx,\ss)$ and $(\xx',\ss')$ are exactly central, with parameters $\tau$ and $\tau'$. Since $\xx'-\xx\in\ker(\AA)$ and $\ss'-\ss\in\im(\AA^\top)$, the two steps are orthogonal, and since all products $x_is_i$ equal $\tau$, it follows that $\langle \xx'/\xx-\vecone,\,\ss'/\ss-\vecone\rangle=0$. Rearranging and using $x_i's_i'=\tau'$ yields
$\sum_i x_i'/x_i+\sum_i s_i'/s_i=n+\sum_i x_i's_i'/(x_is_i)=n+n\tau'/\tau\le2n$.

We then show how, after a suitable reparametrization, the new central point can be obtained from the solution $\aa$ to the nonlinear fixed-point equation $\aa=\HH f(\aa)+\hh$. Crucially, as we also know that the solution satisfies $\aa = \xx'/\xx - \tau / \tau' \cdot \ss'/\ss$,  we also have $\norm{\aa}_1 = O(n)$ as long as $\tau' / \tau = \Theta(1)$, i.e., we take constant size steps. We therefore only need to search for a solution inside an $\ell_1$ ball of radius $O(n)$, and we show that within this ball the nonlinear equation can be solved to high accuracy in $\widetilde O(n^2)$ time.

\paragraph{Reducing a long step to a fix point equation}

Let us now show in more detail how to reduce finding the next central pair to solving a nonlinear equation $\aa = \HH f(\aa) + \hh$. 

\begin{lemma}[Informal version of \Cref{lma:central-path-step}]\label{thm:reduction-informal}
Let $(\xx,\yy,\ss)$ be a strictly feasible primal--dual point satisfying $0.98\tau\le x_is_i\le\tau$ for all $i\in[n]$. Let $\tau'=0.9\tau$, let $\XX = \diag(\xx)$, let $\PP$ be the orthogonal projection onto $\im(\XX \AA^\top)$, let $\QQ=\II-\PP$ be the orthogonal projection onto $\ker(\AA \XX)$, and define
\[
  \HH=\QQ-\PP,\qquad \hh=-2\QQ\Big(\frac{\xx\circ \ss}{\tau'}-\mathbf1\Big),\qquad f(t)=\sqrt{t^2+4}-2\ \ \text{(applied coordinatewise)}.
\]
Then solving (to high accuracy) the fixed-point equation
\[
  \aa=\HH f(\aa)+\hh
\]
lets us recover a strictly feasible point $(\xx^+,\yy^+,\ss^+)$ with $0.98\tau^+\le x_i^+s_i^+\le\tau^+$ for all $i$, where $\tau^+=0.909\tau$. The exact fix point $\aa$ satisfies $\norm{\aa}_1 \leq O(n)$.
\end{lemma}

Suppose we start from a strictly feasible point $(\xx,\yy,\ss)$ satisfying $\norm{\xx\circ \ss/\tau-\vecone}_\infty\le0.02$, and let $\tau'=0.9\tau$ be the new target. We look for the exact central point $(\xx',\ss')$ at parameter $\tau'$, i.e.\ the strictly feasible pair with $x_i's_i'=\tau'$ for all $i$. It is convenient to rescale by the current point: we reparametrize $(\xx',\ss')$ by vectors ${\boldsymbol{\xi}},{\boldsymbol{\sigma}}\in\R^n$ that are defined as ${\boldsymbol{\xi}} := \XX^{-1} \xx'$ and ${\boldsymbol{\sigma}} := \tau'^{-1} \XX \ss'$.  
From our assumptions, we can deduce immediately that all entries of $\xx\circ \ss/\tau'$, the current products relative to the target, lie in $[49/45,17/15]$, i.e.\ slightly above one.

In these coordinates, centrality simply says that $\xi_i\sigma_i=1$ for every $i$, and feasibility becomes two conditions on complementary subspaces. Let $\PP$ be the orthogonal projection onto the image of $\XX \AA^\top$, and let $\QQ=\II-\PP$, the projection onto the kernel of $\AA \XX$. Primal feasibility $\AA \xx'=\bb=\AA \xx$ implies that $\AA \XX({\boldsymbol{\xi}}-\mathbf1)=0$, i.e.\ ${\boldsymbol{\xi}}-\mathbf1$ lies in the range of $\QQ$. For dual feasibility, subtracting $\AA^\top \yy+\ss=\cc$ from $\AA^\top \yy'+\ss'=\cc$ shows that $\ss'-\ss$ must lie in the row space of $\AA$; multiplying by $\XX/\tau'$, this means that ${\boldsymbol{\sigma}}-\xx\circ \ss/\tau'$ lies in the range of $\PP$. The new central point is therefore the unique positive solution of
\[
  \PP({\boldsymbol{\xi}}-\mathbf1)=0,\qquad \QQ\big({\boldsymbol{\sigma}}-\xx\circ \ss/\tau'\big)=0,\qquad \xi_i\sigma_i=1\ \text{ for all }i,
\]
two linear subspace conditions together with one coordinatewise nonlinear condition. We now further show how to parametrize the pair $(\xx', \ss')$ using just a single vector. Note that $\xx'$ would already be a viable single vector parametrization, as $\ss' \xx' = \tau'$ implies that $\ss' = \tau'/ \xx'$; if we know $\xx'$, we also know $\ss'$. However, it will turn out there is a much more convenient parametrization that takes both $\xx'$ and $\ss'$ into account. 

Since $\xi_i\sigma_i=1$ and both numbers are positive, the pair $(\xi_i,\sigma_i)$ is determined by its difference $a_i=\xi_i-\sigma_i$. Indeed, $(\xi_i+\sigma_i)^2=(\xi_i-\sigma_i)^2+4\xi_i\sigma_i=a_i^2+4$, and since $\xi_i+\sigma_i>0$, taking the positive square root gives $\xi_i+\sigma_i=\sqrt{a_i^2+4}$. Together with $\xi_i-\sigma_i=a_i$, this determines both $\xi_i$ and $\sigma_i$; with $f(u)=\sqrt{u^2+4}-2$, applied coordinatewise and normalized so that $f(0)=0$, we obtain the parametrization by $\aa={\boldsymbol{\xi}}-{\boldsymbol{\sigma}}$:
\[
  {\boldsymbol{\xi}}=\mathbf1+\tfrac12\big(f(\aa)+\aa\big),\qquad {\boldsymbol{\sigma}}=\mathbf1+\tfrac12\big(f(\aa)-\aa\big).
\]
Equivalent forms of this parametrization appear in early work on smoothing methods for complementarity problems, most notably through the Chen--Harker--Kanzow--Smale smoothing function~\cite{smale2000algorithms,chenharker,kanzowLP,KOJIMA1991135}. Substituting the two equations above into the two subspace conditions we derived before, we can deduce the primal condition $\PP \aa=-\PP f(\aa)$, as well as the dual condition $\QQ \aa=\QQ f(\aa)-2\QQ(\xx\circ \ss/\tau'-\mathbf1)$. Since $\PP+\QQ=\II$, adding the two equations gives a single equation in $\aa$, namely
\[
  \aa=\HH f(\aa)+\hh,\qquad\text{where } \HH=\QQ-\PP \text{ and } \hh=-2\QQ\big(\xx\circ \ss/\tau'-\mathbf1\big).
\]
Conversely, every solution $\aa$ yields the central point through the formulas above, so each iteration reduces to this fixed-point equation. Forming $\HH$ and $\hh$ takes a single projection, i.e.\ $n^{\omega+o(1)}$ time per iteration. Moreover, we show that any $\hat \aa$ with residual $\norm{\HH f(\hat \aa)+\hh-\hat \aa}_2\le n^{-5}$ suffices to recover an approximately central point for the next iteration. Thus, it remains for us to compute such an approximate fix point in $\Otil(n^2)$ time.

\subsection{Finding the Fix Point}
For the remainder of the technical overview, we sketch how to prove the following main technical theorem of our paper.
\begin{theorem}\label{thm:fast_fix_point}
Let $f(t)=\sqrt{t^2+4}-2$, and consider the fix point equation $\aa=\HH f(\aa)+\hh$, where $\HH\in\R^{n\times n}$ and $\hh\in\R^n$. Suppose that $\norm{\HH}_2\le1$, $\norm{\hh}_2\le n$, and that the equation has a unique solution $\aa$ satisfying $\norm{\aa}_1\le n$.

Then, there is a randomized algorithm that finds a point $\hat \aa\in\R^n$ satisfying
$$
    \norm{\HH f(\hat \aa)+\hh-\hat \aa}_2 \le n^{-5},
    \qquad
    \norm{\hat \aa}_2\le512n.
$$
The algorithm takes expected time $O(n^2\log^4 n)$.
\end{theorem}
\subsubsection{A Simple $\Otil(n^4)$ Time Algorithm.}

Our starting point is the following formula for the derivative of $f$, that we repeatedly will need:
\begin{equation}\label{eq:f-derivative}
f'(t)=\frac{t}{\sqrt{t^2+4}}, \qquad f'(t)^2 = \frac{t^2}{t^2 + 4} = 1 - \frac{4}{t^2 + 4}.
\end{equation}
In particular, this provides us with a bound of $|f'(t)| < 1$ for all $t \in \R$; so $f$ is $1$-Lipschitz continuous. Together with the operator norm bound $\norm{\HH}_2 \leq 1$, this suggests to first analyze a simple fix point iteration. Let $\zz_0 = 0$, and define $\zz_{k+1} = \HH f(\zz_k) + \hh$. For $\aa$ the unique fix point to our function, define the residual $\rr_k = \zz_k - \aa$. By a simple calculation and the mean value theorem, it follows that
\begin{align*}
& \norm{\rr_{k+1}}_2^2 = \norm{\HH f(\zz_k) + \hh - \aa}_2^2 = \norm{\HH(f(\zz_k)-f(\aa))}_2^2 \\
& \leq \norm{f(\zz_k) - f(\aa)}_2^2
\leq \sum_{i=1}^n (z_{k,i}-a_i)^2 \max_{\xi_i\text{ between }z_{k,i}\text{ and }a_i} f'(\xi_i)^2 \\
& \leq \norm{\rr_k}_2^2\Big(1-\frac{4}{(\norm{\zz_k}_2+\norm{\aa}_2)^2+4}\Big)
\leq \norm{\rr_k}_2^2\Big(1-\frac{2}{\norm{\zz_k}_2^2+\norm{\aa}_2^2+2}\Big).
\end{align*}
Here, for the second inequality we applied the mean value theorem, and the third inequality follows from \Cref{eq:f-derivative}. Thus, this iterative scheme always makes progress, and how much progress it makes depends on $\norm{\zz_k}_2^2$ as well as $\norm{\aa}_2^2$. Now remember that for our application, we know that $\norm{\aa}_2^2 \leq n^2$; thus also $\norm{\rr_0}_2^2 \leq n^2$. Since $\norm{\rr_k}_2$ never increases, it follows that $\norm{\zz_k}_2\le\norm{\rr_k}_2+\norm{\aa}_2\le2n$ for all $k$. In particular, we can lower bound, for every $k$, the decrease in the contraction factor by $\frac{2}{5n^2+2}$. We can conclude that after $O(n^2 \log (n))$ many iterations, $\norm{\zz_k-\aa}_2 \leq n^{-5}$. The same is true for the fix point residual, since $\norm{\HH f(\zz_k)+\hh-\zz_k}_2\le2\norm{\zz_k-\aa}_2$.

\begin{algorithm}[H]
\caption{A simple $\Otil(n^4)$ algorithm.}\label{alg:naive-fp}
\begin{algorithmic}[1]
\State $\zz_0\gets0$
\For{$k=0,1,\dots,O(n^2\log n)$}
    \State $\zz_{k+1}\gets\HH f(\zz_k)+\hh$ \Comment{dense product, $O(n^2)$ time}
\EndFor
\State \Return the final iterate
\end{algorithmic}
\end{algorithm}


\subsubsection{Another $\Otil(n^4)$ Algorithm: The Optimization Perspective}
In order to speed up the naive algorithm we just discussed, it will be helpful to put it in the broader framework of (first order) optimization methods. To do so, let us start by rewriting the problem of finding a fix point $\HH f(\aa) + \hh = \aa$ as finding a zero of the map 
$$F: \R^n \rightarrow \R^n, \quad F: \zz \mapsto \zz - \HH f(\zz) - \hh.$$
Write $\Phi(\zz)=\HH f(\zz)+\hh$, so that $F=\II-\Phi$. We will show that the map $F$ is \emph{co-coercive}, a property that generalizes smoothness of convex functions to general operators.
\begin{definition}
We say that a map $F: \R^n \rightarrow \R^n$ is $\beta$-co-coercive if for every $\xx, \yy \in \R^n$
$$
\langle F(\xx) - F(\yy), \xx - \yy \rangle \geq \beta \cdot \norm{F(\xx)-F(\yy)}_2^2. 
$$
\end{definition}
Co-coercive operators have been studied in optimization for a long time, as these are the operators for which the iteration $\zz_{k+1}=\zz_k-\eta F(\zz_k)$ makes progress for a suitable fixed step size $\eta$. For $F = \nabla f(\xx)$, where $f$ is convex and $L$-smooth, we have that $F$ is $1/L$-co-coercive.~\cite{bauschke2017convex} 

Just as co-coercivity generalizes the notion of smoothness to general operators $F: \R^n \rightarrow \R^n$, we can also generalize strong convexity. 

\begin{definition}
    We say that a map $F: \R^n \rightarrow \R^n$ is $\mu$-strongly monotone if  for every $\xx, \yy \in \R^n$
    $$
    \langle F(\xx) - F(\yy), \xx - \yy \rangle \geq \mu \cdot \norm{\xx-\yy}_2^2. 
    $$
\end{definition}
If $f$ is a $\mu$-strongly convex function, then $F = \nabla f$ is $\mu$-strongly monotone. Moreover, this definition also captures the contraction of the map $\HH f(\aa) + \hh$ that we studied before: it is well known that if $\Phi: \R^n \rightarrow \R^n$ has Lipschitz constant $q < 1$, then $\II-\Phi$ is $(1-q)$-strongly monotone.

The reason why we are interested in these two properties of a map is that in this case the following scheme converges rapidly.
\begin{claim}\label{lma:monotone-iteration}
Let $F$ be $\beta$-co-coercive and $\mu$-strongly monotone on a convex set $C\subseteq\R^n$, where $\beta,\mu>0$, and let $\aa\in C$ satisfy $F(\aa)=0$. Fix $\zz_0\in C$ and let $\zz_{k+1}=\zz_k-\beta F(\zz_k)$. Assume that all iterates remain in $C$. Then
\[
    \norm{\zz_k-\aa}_2^2
    \le (1-\beta\mu)^k\norm{\zz_0-\aa}_2^2.
\]
In particular, for $0<\varepsilon<\norm{\zz_0-\aa}_2^2$, after $k=O((\beta\mu)^{-1}\log(\norm{\zz_0-\aa}_2^2/\varepsilon))$ iterations we have $\norm{\zz_k-\aa}_2^2\le\varepsilon$.
\end{claim}

One can now show that our $F$ is $1/2$ co-coercive, as well as $\Omega(1/n^2)$-strongly monotone on the convex set $C=\{\zz:\norm{\zz}_2\le2n\}$:

\begin{claim}\label{lma:F-euclidean}
The map $F(\zz)=\zz-\HH f(\zz)-\hh$ is $1/2$-co-coercive on $\R^n$ and $1/(2(n^2+1))$-strongly monotone on $C=\{\zz:\norm{\zz}_2\le2n\}$.
\end{claim}

To apply \Cref{lma:monotone-iteration}, let $\zz_0=0$ and $\zz_{k+1}=\zz_k-F(\zz_k)/2=(\zz_k+\Phi(\zz_k))/2$. As $\Phi(\aa)=\aa$ and $\Phi$ is $1$-Lipschitz continuous, we have $\norm{\zz_{k+1}-\aa}_2\le\norm{\zz_k-\aa}_2$. Thus, just as before, all iterates stay within $C$. Applying \Cref{lma:monotone-iteration,lma:F-euclidean} recovers an $O(n^2\log n)$ iteration algorithm. This is a slightly damped version of the fix point iteration from above, with the same asymptotic iteration count. Each iteration again requires to evaluate $F(\zz_k)$ which can be done in time $O(n^2)$, so we recover an $\Otil(n^4)$ time algorithm.

\subsubsection{Intermezzo: Coordinate Mirror Descent}

We would now like to push things even further towards our goal of a $\Otil(n^2)$ time algorithm. What limits the analysis above is the small $\Theta(1/n^2)$ strong monotonicity parameter. So let us investigate this issue more carefully. A simple calculation yields
\begin{equation}\label{eq:gain}
    \ip{F(\zz)-F(\yy)}{\zz-\yy}\ge\frac12\sum_{i=1}^n\Big[(z_i-y_i)^2-\big(f(z_i)-f(y_i)\big)^2\Big]
    +\frac12\norm{F(\zz) - F(\yy)}_2^2.
\end{equation}
For $z_i$ close to $y_i$, we expect the expression inside the sum to look roughly like $(1-f'(z_i)^2)(z_i-y_i)^2=\frac{4}{z_i^2+4}(z_i-y_i)^2$. Thus, the poor strong monotonicity bound comes from coordinates with $z_i^2$ as large as $n^2$. However, if our iterates stay inside a ball of radius $O(n)$, we also have that $\frac1n\sum_i z_i^2=O(n)$. In other words, the reciprocal of this coordinate wise curvature is only $O(n)$ on average, even though it can be $O(n^2)$ in the worst case.

If every coordinate satisfied $z_i^2=O(n)$, the same analysis would give a strong monotonicity parameter of order $1/n$, and thus an $O(n\log n)$ iteration algorithm. However, we cannot expect such a bound: even the solution $\aa$ may contain a coordinate with $a_i^2$ of order $n^2$. Instead, we would like to exploit the average bound without requiring all coordinates to be small.

This brings us right back to the toolbox of convex optimization, where coordinate descent methods were developed to exploit precisely this scenario. Instead of updating the full iterate in every iteration, a coordinate descent method samples a single coordinate at random and updates only that coordinate. The advantage is that we can now use \emph{importance sampling}~\cite{coordinatedescent}: coordinates are sampled according to their local curvature, and coordinates with weak curvature are sampled more often. In our setting, this suggests sampling coordinates with large $|z_i|^2$ more often. 

We implement this idea using coordinate \emph{mirror descent}. Mirror Descent~\cite{nemirovskij1983problem,beck2003mirror} is a well studied generalization of gradient descent, which requires as an additional design choice a differentiable, strictly convex function $\Psi: \R^n \rightarrow \R$, from now on called the \emph{regularizer}.  Mirror Descent then is the iterative scheme
$$
    \zz_{k+1}
    =(\nabla\Psi)^{-1}
        \big(\nabla\Psi(\zz_k)-\eta F(\zz_k)\big).
$$
Here we assume that the inverse gradient is well defined. Thus, we first map $\zz_k$ to its dual variable $\nabla\Psi(\zz_k)$, take a step in the direction $-F(\zz_k)$, and then map back to the primal space. For $\Psi(\zz)=\norm{\zz}_2^2/2$, this is precisely standard gradient descent when $F=\nabla f$. Now define the Bregman divergence between two points $\xx, \zz \in \R^n$ as
$$
    D_\Psi(\xx,\zz) := \Psi(\xx)-\Psi(\zz)-\ip{\nabla\Psi(\zz)}{\xx-\zz}.
$$
The following generalization of strong monotonicity is thus natural.
\begin{definition}
    Let $\Psi : \R^n \rightarrow \R$ be convex and differentiable. Then, we say that a map $F: \R^n \rightarrow \R^n$ is $\mu$-strongly monotone with respect to $D_{\Psi}$ if  for every $\xx, \yy \in \R^n$
    $$
    \langle F(\xx) - F(\yy), \xx - \yy \rangle \geq \mu \cdot D_{\Psi}(\xx, \yy). 
    $$    
\end{definition}
Below we state our coordinate mirror descent theorem. The intuition is that we are performing standard coordinate descent on the ``dual'' space, where the strong convexity assumptions of $\sigma_i$ on each coordinate turn into a smoothness of $2/\sigma_i$ in the corresponding dual coordinate. The smoothness of the dual coordinate determines the sampling probability of this coordinate; as in standard coordinate descent, we want to sample coordinates with worse smoothness parameter more often, which is why we choose $p_i \propto \sigma_i^{-1}$. When coordinate $i$ is sampled, we take a step of size $\eta / p_i$, so that the expected step remains as $-\eta F(\zz)$. 


\begin{theorem}[Coordinate Mirror Descent (informal)]\label{thm:coordinate_md_overview}
Let $F:\R^n\to\R^n$ have a zero $\aa$, let $\psi:\R\to\R$ be differentiable and strictly convex, and let $\Psi:\R^n\to\R$ be defined by $\Psi(\zz)=\sum_{i=1}^n\psi(z_i)$. Assume that $F$ is $\beta$-co-coercive and $\mu$-strongly monotone relative to $D_\Psi$.

Fix $\zz\in\R^n$ and numbers $\sigma_i>0$. Let $\Lambda \geq  \sum_i\sigma_i^{-1}$, set $p_i=\sigma_i^{-1}/\Lambda$, and choose the step size $\eta=\beta/(4\Lambda)$. For each $i$, let
\[
  \hat z_i=(\psi_i')^{-1}\Big(\psi_i'(z_i)-\frac{\eta}{p_i}\,F_i(\zz)\Big).
\]
Assume further that $\psi_i$ is $\sigma_i/2$-strongly convex on the interval between $z_i$ and $\hat z_i$.

Sample an index $i$ with probability $p_i$. Set $z'_i=\hat z_i$ and for $j \neq i$, keep $z'_j = z_j$. With the remaining probability $1 - \sum_i p_i$ set $\zz' = \zz$. Then
\[
  \E{D_\Psi(\aa,\zz')}
  \le
  \Big(1-\frac{\beta\mu}{8\Lambda}\Big)D_\Psi(\aa,\zz).
\]
\end{theorem}
Thus, every step contracts the divergence to the solution by a factor $1-\beta\mu/(8\Lambda)$ in expectation, and $O\big(\frac{\Lambda}{\beta\mu}\log\frac{D_\Psi(\aa,\zz_0)}{\epsilon}\big)$ steps suffice to reach divergence $\epsilon$. The crucial point is that this number depends on the curvature parameters only through $\Lambda\ge\sum_i\sigma_i^{-1}$, the \emph{sum} of the inverse curvatures. A full mirror descent step would instead pay for the worst coordinate in every step, which corresponds to $n\cdot\max_i\sigma_i^{-1}$ many coordinate updates. In the next section, we show that for our application we have $\Lambda = \Theta(n^2)$ and $\beta, \mu = \Theta(1)$, so that $\Otil(n^2)$ single coordinate steps suffice. As a single coordinate step can be implemented in $\Otil(n)$ time, this will yield an $\Otil(n^3)$ algorithm.

\subsubsection{An $\Otil(n^3)$ Time Algorithm from Coordinate Mirror Descent}\label{sec:our_alg_overview}
We next show how to use \Cref{thm:coordinate_md_overview} for an $\Otil(n^3)$ time algorithm. Remember the observations that we already made. On one hand, our $F$ is $1/2$-co-coercive. On the other hand, our Euclidean strong monotonicity bound is only of order $1/n^2$. But, we have also already sketched that on average over its coordinates, $F$ should have much better strong monotonicity parameters.

Thus, in order to use \Cref{thm:coordinate_md_overview}, our first task will be to find a regularizer $\psi:\R\rightarrow\R$ such that, for $\Psi(\zz)=\sum_i\psi(z_i)$, $F$ is $\Omega(1)$-strongly monotone with respect to $D_\Psi$, and such that $\Psi$ on average has coordinate-wise strong convexities small enough for just $O(n^2 \log n)$ iterations, as long as iterates remain in a ball of radius $O(n)$.

\paragraph{Finding the regularizer}

To find such a regularizer, we return to the identity that we observed before in \Cref{eq:gain}. For any two points $\zz,\yy\in\R^n$, we have
\begin{equation}\label{eq:coordinate-defect}
    \ip{F(\zz)-F(\yy)}{\zz-\yy}
    \ge\frac12\sum_{i=1}^n\Big[(z_i-y_i)^2-\big(f(z_i)-f(y_i)\big)^2\Big]
    +\frac12\norm{F(\zz)-F(\yy)}_2^2.
\end{equation}
The expression inside the sum suggests how to choose the regularizer. Indeed, for $s<t$, the fundamental theorem of calculus and Cauchy--Schwarz  give
\begin{align*}
    & (t-s)^2-(f(t)-f(s))^2
    =(t-s)^2-\Big(\int_s^t f'(u)\,du\Big)^2 \\
    &\geq (t-s)^2 - (t-s)\int_s^t f'(u)^2\,du \ge(t-s)\int_s^t(1-f'(u)^2)\,du.
\end{align*}
Consequently, a very natural choice would be a regularizer with curvature $\psi_{\mathrm{ideal}}''(t)=\frac14(1-f'(t)^2)=1/(t^2+4)$. Integrating twice, and choosing $\psi_{\mathrm{ideal}}(0)=\psi_{\mathrm{ideal}}'(0)=0$, gives $\psi_{\mathrm{ideal}}(t)=\frac{t}{2}\arctan(t/2)-\frac12\log(1+t^2/4)$. To simplify the formulas, we instead replace $1/(t^2+4)$ by $1/(2+|t|)^2$. This only decreases the curvature by a factor of at most two, since $t^2+4\le(2+|t|)^2\le2(t^2+4)$. After integration, with the same normalization at zero, we obtain
$$
    \psi(t)=\frac{|t|}{2}-\log(1+|t|/2),
    \qquad
    \Psi(\zz)=\sum_i\psi(z_i).
$$
We still have $1-f'(t)^2\ge4\psi''(t)$. It is then straightforward to show the following lemma.

\begin{lemma}[Co-Coercivity \& Relative Strong Monotonicity]\label{lma:F_strong_monotone_overview}
For every $\zz,\yy\in\R^n$, we have
$$
    \ip{F(\zz)-F(\yy)}{\zz-\yy}
    \ge2\bigl(D_\Psi(\zz,\yy)+D_\Psi(\yy,\zz)\bigr)
       +\frac12\norm{F(\zz)-F(\yy)}_2^2.
$$
In particular, $F$ is $2$-strongly monotone with respect to $D_\Psi$.
\end{lemma}

The poor Euclidean curvature has thus moved into $\psi''$, where we can account for it through the sampling probabilities. For any current point $\zz$ with $\norm{\zz}_2=O(n)$, the coordinate curvatures have good average behavior. More precisely, the quantity relevant to \Cref{thm:coordinate_md_overview} is the average reciprocal curvature:
$$
    \frac1n\sum_{i=1}^n\frac{1}{\psi''(z_i)}
    =\frac1n\sum_{i=1}^n(2+|z_i|)^2
    =\frac{4n+4\norm{\zz}_1+\norm{\zz}_2^2}{n}
    =O(n).
$$
Thus, although an individual coordinate may have curvature as small as order $1/n^2$, the mean of the inverse coordinate curvatures is $O(n)$ instead of $O(n^2)$. 

\paragraph{Adjusting Sampling by $r_i^2$} The above suggests sampling coordinate $i$ proportional to $1/\psi''(z_i) = (2+|z_i|)^2$. However, to apply \Cref{thm:coordinate_md_overview}, a curvature bound at the current point is not enough. Instead, we need a uniform lower bound on the curvature along the entire update interval. To ensure this property, we deliberately overestimate the inverse curvature, or equivalently underestimate the curvature itself. This translates into more conservative step sizes. Let $\rr=\HH f(\zz)+\hh-\zz=-F(\zz)$, and set
$$
    \sigma_i=\frac{1}{(2+|z_i|)^2+r_i^2},
    \qquad
    p_i=\frac{\sigma_i^{-1}}{\Lambda},
    \qquad
    \eta=\frac{1}{8\Lambda},
$$
where $\Lambda\ge\sum_i\sigma_i^{-1}$. Thus, even though the local curvature is given by $1/(2+|z_i|)^2$, we sample using the slightly larger weights $(2+|z_i|)^2+r_i^2$. Since $\beta=1/2$, the coordinate update from \Cref{thm:coordinate_md_overview} becomes
$$
    z_i'=(\psi')^{-1}\Big(\psi'(z_i)+\frac{\sigma_i r_i}{8}\Big).
$$

\paragraph{Cleanup: Bounding the Size of the Iterates}
In the above paragraphs we silently assumed that our iterates stay inside an $\ell_2$ ball of radius $O(n)$ at all times. However, our iterative scheme based on mirror descent does not directly guarantee this property anymore. Thus, we need to modify the algorithm to project iterates back into this ball. Now, remember that the solution to the fixpoint equation in fact satisfies $\norm{\aa}_1\le n$; thus, we can even try to keep our iterates inside an $\ell_1$ ball of radius $O(n)$, which would also imply the desired Euclidean norm bound.

Standard techniques such as computing a Bregman projection would take $\Omega(n)$ time per iteration, so we resort to using a custom procedure $\textsc{Cleanup}(\zz)$. This procedure will enforce the desired Euclidean norm bound, while keeping the $\ell_1$ norm bounded by $O(n\log n)$. It has the advantage that it is discrete, easy to implement, and makes a quantifiable amount of progress for every coordinate it changes. This last property will be crucial for bounding the total work performed by cleanup.

Cleanup works as follows. We partition the coordinates into $O(\log n)$ disjoint buckets $B_0 := \setof{i: 0 \leq |z_i| < 2}$, and $B_j = \setof{i: 2^j \leq |z_i| < 2^{j+1}}$ for $j \geq 1$. If $|B_j| 2^j > 160n$, then we must also have $\norm{\zz}_1 > 160n$. We call such a bucket \emph{violated}. The idea now is that while a violated bucket exists, it serves as a certificate that $\norm{\zz}_1 > 160n$. Thus, cleanup works very simply: while a violated bucket exists, choose the largest such scale $j$, and replace $z_i$ by $z_i/3$ for every $i\in B_j$. Repeat until no bucket is violated.

Once cleanup terminates, every nonempty bucket has $|B_j| \le160n$ and satisfies $|B_j| 2^j \le160n$. Thus, we immediately get that $\norm{\zz}_1 \le n+\sum_j 2^{j+1}|B_j| =O(n\log n)$. More importantly, the squared Euclidean norm is bounded by a geometric sum:
$$
    \norm{\zz}_2^2
    \le n+\sum_j 2^{2(j+1)}|B_j|
    \le n+O(n) \cdot \sum_{j} 2^j
    =O(n^2).
$$
This is the bound we need to keep the total sampling weight of order $n^2$. 

\paragraph{The Full $\Otil(n^3)$ Time Algorithm.} We recap and end this section with a pseudo code of the algorithm, given in \Cref{alg:overview}. In the algorithm, $\Lambda=\Theta(n^2)$ is a sufficiently large fixed normalization. Compared to the naive fix point iteration, we have not reduced the number of iterations, which is still $O(n^2\log n)$. Instead, each iteration became much cheaper: only a single coordinate is updated, which can be done in time $\Otil(n)$.

\begin{algorithm}[H]
\caption{Coordinate Mirror Descent}\label{alg:overview}
\begin{algorithmic}[1]
\State $\zz\gets \veczero$
\For{$O(n^2\log n)$ iterations}
    \State $\rr\gets\HH f(\zz)+\hh-\zz$;\quad $w_i\gets(2+|z_i|)^2+r_i^2$ for all $i$
    \State Sample $i$ with probability $w_i/\Lambda$; with probability $1-\sum_iw_i/\Lambda$, skip this iteration
    \State $z_i\gets(\psi')^{-1}\big(\psi'(z_i)+r_i/(8w_i)\big)$ \Comment{mirror descent step}
    \State $\textsc{Cleanup}(\zz)$ \Comment{restore the bucket bounds}
\EndFor
\State \Return $\zz$
\end{algorithmic}
\end{algorithm}

\subsubsection{Implementing Coordinate Mirror Descent in $\Otil(n^2)$ Time}
We finally sketch how to implement the previous algorithm to instead run in time $\Otil(n^2)$. To overcome the $\Otil(n^3)$ barrier, we use data structures to implement each update step in amortized $\Otil(1)$ time instead of $\Otil(n)$ as before. This is achieved by exploiting the particular updates and sampling probabilities of our algorithm: we use the non-uniformity of the sampling probabilities in each mirror descent iteration. The full proof can be found in \Cref{sec:implementation}.

The main implementation work can be split into two different data structure problems, which we describe next.
\paragraph{Fast access to $r_i$.}
Each update is given by $z_i'=(\psi')^{-1}(\psi'(z_i)+\frac{\sigma_i r_i}{8})$, i.e., we need to compute $r_i$ to implement the step. However, computing
\begin{equation}\label{eq:inner_product_full}
    r_i=\sum_{j=1}^n H_{ij}f(z_j)+h_i-z_i
\end{equation}
from scratch takes $O(n)$ time. On the other hand, explicitly maintaining
every residual coordinate throughout the iterations is equally expensive. Indeed, replacing $z_i$ by
$z_i'$ changes the residual, for every $j \neq i$, according to
\begin{equation}\label{eq:coordinate_update}    
    r'_j
    =r_j+H_{ji}\bigl(f(z_i')-f(z_i)\bigr).
\end{equation}
As $\HH$ may be dense, one coordinate change can affect all $n$ residual coordinates, which takes $O(n)$ time per update to perform. Nevertheless, our implementation will be a combination of computing certain inner products from scratch in each iteration, and keeping others stored,  ready to be queried on demand. Our main observation towards this is that we do not access these coordinates equally
often. The sampling probability of coordinate $i$ is given by
\begin{equation}\label{eq:sampling_probs}
    \Pr[I=i]
    =\frac{(2+|z_i|)^2+r_i^2}{\Lambda}.
\end{equation}
For the sake of exposition, we ignore the $r_i^2$ terms in the numerator. Then the above tells us that coordinate $i$ gets sampled proportional to its \emph{squared} magnitude $(2+|z_i|)^2$, i.e., coordinates with large magnitude are sampled significantly more frequently than smaller coordinates. Thus, it appears to make sense to spend more effort keeping their residuals available for query access.

For intuition, suppose two coordinates $i_0, i_1$ have magnitude of order $n$,
while all others have magnitude $O(1)$, and these magnitudes remain roughly
unchanged for a while. Then we expect almost all updated coordinates to be $i_0$ or $i_1$, as the probability of any other coordinate to be sampled is just roughly $1/n^2$ per coordinate (remember that $\Lambda = \Theta(n^2)$). Thus, whenever coordinate $i_0$ gets updated, we can just update $r_{i_0}$ and $r_{i_1}$, using the formula in \Cref{eq:coordinate_update}, leaving all other coordinates unchanged. In the unlikely case that an index $i \neq i_0, i_1$ gets sampled, we then simply compute the residual $r_i$ by directly computing the inner product in \Cref{eq:inner_product_full}, spending $O(n)$ time in this case. Thus in this simplified setting, the expected work per iteration is just given by $O(1)$.

We show how to implement a simple data structure that makes this idea work at every scale.
Assign a label $\ell(i)$ to each coordinate, with larger labels
corresponding to larger magnitudes, and split the inner product as
$$
    r_i
    =
    \underbrace{
        \sum_{\ell(j)<\ell(i)}H_{ij}f(z_j)
    }_{\text{stored explicitly}}
    +
    \underbrace{
        \sum_{\ell(j)\ge\ell(i)}H_{ij}f(z_j)
    }_{\text{computed when queried}}
    +h_i-z_i.
$$
For every coordinate, we store the contribution from coordinates with
smaller labels. The remaining contribution is computed only when that
coordinate is queried.

Maintaining the stored part is simple. When coordinate $i$ changes, its contribution is included precisely in the caches of coordinates $j$ with labels $\ell(j) > \ell(i)$. We update those caches explicitly using \Cref{eq:coordinate_update}. Thus,
both querying coordinate $i$ and reporting its new value only require
visiting coordinates whose labels are at least as large as its own.

Why is this cheap on average? Cleanup guarantees that there are only
$O(n/s)$ coordinates of magnitude at least $s$. If labels track magnitudes
within constant factors, querying or updating coordinate $i$ therefore
costs roughly $O(n / |z_i|)$. Multiplying this cost by the sampling probability gives
\begin{align*}
    \sum_{i=1}^n\frac{(2+|z_i|)^2}{\Lambda}
        O\left(\frac{n}{|z_i|}\right) 
    =\frac{n}{\Lambda}
        \sum_{i=1}^nO\left(\frac{(2+|z_i|)^2}{|z_i|}\right) \leq O\left(\frac{n(n+\norm \zz_1)}{n^2}
      \right)
    \leq O(\log n),
\end{align*}
where in the last inequality we used the bound
$\norm \zz_1=O(n\log n)$.

\paragraph{Sampling from the distribution.}
Finally, we sketch how to sample from the required distribution in each iteration. The sampling weights split into two parts,
$$
    w_i=(2+|z_i|)^2+r_i^2.
$$
The first part is easy to handle. Using a standard weighted sampler, we
can maintain the weights $(2+|z_i|)^2$ with $O(\log n)$ update and sampling
time. We can also explicitly maintain the sum $S=\sum_i(2+|z_i|)^2$. If we then also knew $\norm \rr_2^2$ and could sample proportionally to $r_i^2$,
we could generate our index $I$ as follows. Draw $\pi$ uniformly from $[0,1]$. If $\pi \in [0, S/\Lambda)$, use the standard weighted sampler. If instead $\pi \in [\frac S\Lambda, \frac{S+\norm{\rr}_2^2}{\Lambda}]$, we can use the residual sampler. For the remaining case, we can safely skip the iteration. The probability of returning coordinate $i$ would then be exactly $w_i/\Lambda$, as desired.

Unfortunately, computing the full residual vector requires a dense
matrix--vector product $\HH f(\zz)$, costing $O(n^2)$ time. Doing this in every
iteration would be much too expensive. We show how to overcome this issue using a JL sketch tree that lets us generate a residual sample in $\Otil(n)$ time without computing the full residual. The construction uses norm estimates to walk down a balanced binary tree, and is quite standard \cite{mdp}. From the mirror descent analysis also follows that we need to call this sampler only $O(n)$ many times in expectation, leading to total expected work of $\Otil(n^2)$ for the sampling. 


\section{Preliminaries}
\paragraph{Notation.}We write $[n]=\{1,\dots,n\}$ and $\mathbf1$ for the all-ones vector. For vectors $\xx,\ss\in\R^n$, $\xx\circ \ss$ denotes the entrywise product, and quotients such as $\xx'/\xx$ are taken entrywise; inequalities between vectors such as $\xx>0$ also hold entrywise. For $\xx\in\R^n$, we write $\XX=\operatorname{diag}(\xx)$. A scalar function applied to a vector, such as $f(\aa)$, acts coordinatewise. We write $\ip{\xx}{\yy}=\xx^\top \yy$ for the standard inner product, $\norm{\xx}_p$ for the $\ell_p$ norm, and $\norm{\HH}_2$ for the spectral norm of a matrix $\HH$. For a matrix $\MM$, $\operatorname{im}(\MM)$ and $\ker(\MM)$ denote its image and kernel. Throughout, $\log$ denotes the natural logarithm and $\log_2$ the binary logarithm, and $\widetilde O(\cdot)$ hides factors polylogarithmic in $n$. We write $\omega$ for the exponent of matrix multiplication, so that two $n\times n$ matrices can be multiplied in $n^{\omega+o(1)}$ time. For a differentiable convex function $\Psi$, we write $D_\Psi(\xx,\yy)=\Psi(\xx)-\Psi(\yy)-\ip{\nabla\Psi(\yy)}{\xx-\yy}$ for its Bregman divergence.

\paragraph{Computational Model.} For ease of exposition, we present our algorithm in exact real arithmetic: we assume that elementary operations, including square roots, take constant time, and that a standard Gaussian random variable can be sampled in constant time. This assumption is only for simplicity, and we expect that the algorithm can be implemented in finite-precision arithmetic with polylogarithmic overhead. We believe that the most delicate operation of our algorithm is computing a matrix inverse (or projection) in fast matrix-multiplication time, but fortunately the numerical stability of fast matrix multiplication and inversion is well understood~\cite{demmel2007fast1, demmel2007fast2}. In contrast to previous fast algorithms, our approach also never updates inverses through the Woodbury identity, which is more involved to numerically analyse~\cite{ghadiri2023bit}.

\section{Reduction to Fixed Point}
In this section, we prove our main theorem about linear programming in matrix multiplication time, which is a slightly more detailed version of \Cref{thm:main-intro}. 
\begin{theorem}\label{thm:main}
Let $\AA\in\R^{d\times n}$, $\bb\in\R^d$, and $\cc\in\R^n$, with
$n\ge100$. Suppose that $\AA$ has full row rank, that the feasible region
$$
    \{\xx\in\R^n:\AA \xx=\bb,\ \xx\ge0\}
$$
is nonempty, and that a bound $R>0$ is given such that every feasible
point satisfies $\norm{\xx}_\infty\le R$. Then, for every
$0<\epsilon<1$, there is a randomized algorithm that returns
$\hat \xx\ge0$ satisfying
$$
    \cc^\top\hat \xx
    \le
    \min_{\AA \xx=\bb,\ \xx\ge0}\cc^\top \xx
    +\epsilon R\norm{\cc}_\infty,
$$
and
$$
    \norm{\AA\hat \xx-\bb}_1
    \le
    \epsilon\left(
        R\sum_{i,j}|A_{ij}|+\norm{\bb}_1
    \right).
$$
The algorithm takes expected time
$$
    O\left((d+n)^{\omega+o(1)}
        \log\left(\frac n\epsilon\right) + n^2 \log^4 n \log\left(\frac n\epsilon\right)\right).
$$
\end{theorem}

In order to prove the theorem, we will need the following additional lemma.
\begin{lemma}\label{lma:central-path-step}
Let $\AA\in\R^{d \times n}$, $\bb\in\R^d$, and $\cc\in\R^n$, with $n\ge100$. Suppose that $(\xx,\yy,\ss)$ is a strictly feasible primal--dual point, i.e.,
$$
    \AA \xx=\bb,\qquad \AA^\top \yy+\ss=\cc,\qquad \xx,\ss>0,
$$
and, for some $\tau>0$,
$$
    0.98\tau\le x_is_i\le\tau
    \qquad\text{for every }i\in[n].
$$
Then using one oracle call to \Cref{thm:fast_fix_point} and $O((d+n)^{\omega+o(1)})$ additional work, we can find a strictly feasible
primal--dual point $(\xx^+,\yy^+,\ss^+)$ satisfying
$$
    0.98\tau^+\le x_i^+s_i^+\le\tau^+
    \qquad\text{for every }i\in[n],
    \qquad
    \tau^+=0.909\tau.
$$
\end{lemma}
Before we prove the lemma above, we show how to prove \Cref{thm:main} from it.
\begin{proof}[Proof of \Cref{thm:main}]
By a standard linear-time initialization reduction (\cite{yetoddmizuno}, see also \Cref{appendix:IPMreduction} for a full statement), we may instead solve an auxiliary LP  with $n+2$ variables and $d+1$ constraints, which has an explicitly given strictly feasible primal--dual pair $(\xx, \ss)$ with  $x_i s_i \in [1-\delta,1+\delta]$ for all $i$, where $\delta = \epsilon / (100n)$. Taking $\tau_0=1+\delta$, this point satisfies the assumptions of \Cref{lma:central-path-step}.

We now repeatedly apply \Cref{lma:central-path-step}, reducing the parameter by a factor of $0.909$ each time. After
$O(\log(n/\epsilon))$ steps, the parameter is at most
$\delta^2/(n+2)$. The resulting strictly feasible primal--dual point
therefore has duality gap at most $\delta^2$.

The recovery guarantee of the reduction gives a nonnegative vector
$\hat \xx$ satisfying
$$
    \cc^\top\hat \xx
    \le \min_{\AA \xx=\bb,\ \xx\ge0}\cc^\top \xx
       +\delta R\norm{\cc}_\infty,
$$
and
$$
    \norm{\AA\hat \xx-\bb}_1
    \le4n\delta\left(
        R\sum_{i,j}|A_{ij}|+\norm{\bb}_1
    \right),
$$
which imply the claimed bounds.

The runtime claims follow from \Cref{lma:central-path-step} and \Cref{thm:fast_fix_point}.
\end{proof}
\begin{remark}
    We have not tried to optimize the factor $\log^4 n$ in \Cref{thm:main}, and believe one can significantly reduce the number of logarithmic factors.
\end{remark}

\begin{proof}[Proof of \Cref{lma:central-path-step}]
Let $(\xx',\ss')$ be the strictly feasible primal--dual pair satisfying
$x_i's_i'=0.9\tau$ for every $i\in[n]$, i.e., the exact new central
pair. Set $\tau'=0.9\tau$ and $\XX=\operatorname{diag}(\xx)$, and
reparametrize $(\xx',\ss')$ using vectors ${\boldsymbol{\xi}},{\boldsymbol{\sigma}}\in\R^n$ as follows:
$$
    \xx'=\XX{\boldsymbol{\xi}},\qquad \ss'=\tau'\XX^{-1}{\boldsymbol{\sigma}}.
$$
We first derive equations for the exactly central point at parameter
$\tau'$. We will then show how an approximate solution to these equations
gives the desired approximately central point.

Let $\PP$ be the orthogonal projection onto
$\operatorname{im}(\XX \AA^\top)$, and let $\QQ=\II-\PP$. Thus, $\QQ$
projects onto $\ker(\AA \XX)$. The new primal feasibility equation is $\AA \xx'=\bb=\AA \xx$. Substituting $\xx'=\XX{\boldsymbol{\xi}}$ and $\xx=\XX\mathbf1$, this is equivalent to $\AA \XX({\boldsymbol{\xi}}-\mathbf1)=0$
or, equivalently,
$$
    \PP({\boldsymbol{\xi}}-\mathbf1)=0.
$$
For dual feasibility, subtract the current equation
$\AA^\top \yy+\ss=\cc$ from the desired equation $\AA^\top \yy'+\ss'=\cc$.
This gives $\ss'-\ss=-\AA^\top(\yy'-\yy)$. Multiplying by $\XX/\tau'$, we obtain ${\boldsymbol{\sigma}}-\frac{\XX \ss}{\tau'}=-\frac1{\tau'}(\AA \XX)^\top(\yy'-\yy)$. Thus, ${\boldsymbol{\sigma}}-\frac{\XX \ss}{\tau'}$ must belong to $\operatorname{im}(\XX \AA^\top)$, or equivalently,
$$
    \QQ\left({\boldsymbol{\sigma}}-\frac{\XX \ss}{\tau'}\right)=0.
$$
The feasibility and centrality equations for our reparametrized central point are therefore
$$
    \PP({\boldsymbol{\xi}}-\mathbf1)=0,\qquad
    \QQ\left({\boldsymbol{\sigma}}-\frac{\XX \ss}{\tau'}\right)=0,\qquad
    \xi_i\sigma_i=1,\qquad
    {\boldsymbol{\xi}},{\boldsymbol{\sigma}}>0.
$$

Notice that, under the exact centrality condition, we could
parametrize the desired pair by $\xx'$ alone: once $\xx'>0$ is given,
we must set $s_i'=\tau'/x_i'$. In the scaled variables, this is simply
$\sigma_i=1/\xi_i$. We instead use a different parametrization,
chosen so that the feasibility equations become a nice fixed-point
problem. Define
$$
    \aa={\boldsymbol{\xi}}-{\boldsymbol{\sigma}}.
$$
Since $\xi_i\sigma_i=1$, we have
$$
    a_i^2
    =(\xi_i-\sigma_i)^2
    =(\xi_i+\sigma_i)^2-4\xi_i\sigma_i
    =(\xi_i+\sigma_i)^2-4.
$$
Both coordinates are positive, so their sum is positive and
$$
    \xi_i+\sigma_i=\sqrt{a_i^2+4}.
$$
Adding the difference equation $\xi_i-\sigma_i=a_i$ gives
$2\xi_i=\sqrt{a_i^2+4}+a_i$. Subtracting that difference equation
instead gives $2\sigma_i=\sqrt{a_i^2+4}-a_i$. Hence,
$$
    \xi_i=\frac{\sqrt{a_i^2+4}+a_i}{2},
    \qquad
    \sigma_i=\frac{\sqrt{a_i^2+4}-a_i}{2}.
$$
Define $f(t)=\sqrt{t^2+4}-2$, where we subtract $2$ for convenience and to normalize the function so that $f(0)=0$. The recovery formulas above become
$$
    {\boldsymbol{\xi}}=\mathbf1+\frac{f(\aa)+\aa}{2},
    \qquad
    {\boldsymbol{\sigma}}=\mathbf1+\frac{f(\aa)-\aa}{2}.
$$
Substituting into the first feasibility equation gives
$$
    0=\PP({\boldsymbol{\xi}}-\mathbf1)
      =\frac12\PP f(\aa)+\frac12\PP \aa,
$$
and therefore
$$
    \PP \aa=-\PP f(\aa).
$$
Similarly, substituting into the second equation gives
$$
    0=\QQ\left({\boldsymbol{\sigma}}-\frac{\XX \ss}{\tau'}\right)
      =\frac12\QQ f(\aa)-\frac12\QQ \aa-\QQ\left(\frac{\XX \ss}{\tau'}-\mathbf1\right),
$$
so
$$
    \QQ \aa=\QQ f(\aa)-2\QQ\left(\frac{\XX \ss}{\tau'}-\mathbf1\right).
$$
Adding these equations and using $\PP+\QQ=\II$, we obtain
$$
    \aa=(\QQ-\PP)f(\aa)-2\QQ\left(\frac{\XX \ss}{\tau'}-\mathbf1\right).
$$
Thus, defining
$$
    \HH=\QQ-\PP,\qquad \hh=-2\QQ\left(\frac{\XX \ss}{\tau'}-\mathbf1\right),
$$
the desired central point corresponds exactly to a solution of
$$
    \aa=\HH f(\aa)+\hh.
$$

We next verify the assumptions of \Cref{thm:fast_fix_point}. As $\HH = \QQ-\PP$ is a reflection, we clearly have $\norm{\HH}_2 = 1$. Moreover, the assumptions on the current coordinate products imply
$$
    \frac{49}{45}
    =\frac{0.98}{0.9}
    \le \frac{x_is_i}{\tau'}=\frac{x_is_i}{0.9\tau}
    \le\frac1{0.9}
    =\frac{10}{9}.
$$
In particular, $0\le \frac{x_is_i}{\tau'}-1\le1/9$, and hence
$$
    \norm{\hh}_2
    =2\norm{\QQ\left(\frac{\XX \ss}{\tau'}-\mathbf1\right)}_2
    \le2\norm{\frac{\XX \ss}{\tau'}-\mathbf1}_2
    \le\frac{2\sqrt n}{9}
    \le n.
$$
We next show that $\norm{\aa}_1\le n$. As we have ${\boldsymbol{\xi}}-\mathbf1 \in \im\QQ$ and ${\boldsymbol{\sigma}}-\frac{\XX \ss}{\tau'} \in \im\PP$ and these spaces are orthogonal, we can compute
\begin{align*}
    0
    &=\ip{{\boldsymbol{\xi}}-\mathbf1}{{\boldsymbol{\sigma}}-\frac{\XX \ss}{\tau'}}\\
    &=\sum_i\xi_i\sigma_i-\sum_i\frac{x_is_i}{\tau'}\xi_i-\sum_i\sigma_i+\sum_i\frac{x_is_i}{\tau'}\\
    &=n-\sum_i\frac{x_is_i}{\tau'}\xi_i-\sum_i\sigma_i+\sum_i\frac{x_is_i}{\tau'}.
\end{align*}
Using that $\frac{x_is_i}{\tau'}\ge1$, it follows from the above that
$$
    \sum_i(\xi_i+\sigma_i)
    \le\sum_i\frac{x_is_i}{\tau'}\xi_i+\sum_i\sigma_i
    =n+\sum_i\frac{x_is_i}{\tau'}
    \le\frac{19n}{9}.
$$
Since $a_i=\xi_i-\sigma_i$ and $\xi_i\sigma_i=1$, we have
\begin{align*}
    & a_i^2 =(\xi_i-\sigma_i)^2 =(\xi_i+\sigma_i)^2-4\xi_i\sigma_i\\
    &=(\xi_i+\sigma_i)^2-4 =(\xi_i+\sigma_i-2)(\xi_i+\sigma_i+2).
\end{align*}
Taking square roots gives
$$
    |a_i|
    =\sqrt{(\xi_i+\sigma_i-2)(\xi_i+\sigma_i+2)}.
$$
Cauchy--Schwarz therefore yields
\begin{align*}
    \norm{\aa}_1
    &\le
    \sqrt{
        \left(\sum_i(\xi_i+\sigma_i-2)\right)
        \left(\sum_i(\xi_i+\sigma_i+2)\right)
    }\\
    &=\sqrt{\left(\sum_i(\xi_i+\sigma_i)-2n\right)\left(\sum_i(\xi_i+\sigma_i)+2n\right)}\\
    &\le\sqrt{\frac n9\cdot\frac{37n}{9}}
     =\frac{\sqrt{37}}9\,n
     <n.
\end{align*}
Finally, the fixed point is unique. Indeed, $|f'(u)|<1$ implies
$|f(u)-f(v)|<|u-v|$ for distinct scalars $u,v$. Thus, for
distinct vectors $\uu,\vv$,
$$
    \norm{\HH(f(\uu)-f(\vv))}_2
    \le\norm{f(\uu)-f(\vv)}_2
    <\norm{\uu-\vv}_2,
$$
which rules out two distinct fixed points.

We may now invoke \Cref{thm:fast_fix_point}. Let $\hat \aa$ denote
its approximate solution, and write
$$
    \rr=\HH f(\hat \aa)+\hh-\hat \aa,
    \qquad
    \norm{\rr}_2\le n^{-5},
    \qquad
    \norm{\hat \aa}_2\le512n.
$$
Define the approximate scaled coordinates by
$$
    \widehat\xi_i
    =\frac{\sqrt{\hat a_i^2+4}+\hat a_i}{2},
    \qquad
    \widehat\sigma_i
    =\frac{\sqrt{\hat a_i^2+4}-\hat a_i}{2}.
$$
They are positive because $\sqrt{\hat a_i^2+4}>|\hat a_i|$.
Their products are exactly one:
$$
    \widehat\xi_i\widehat\sigma_i
    =\frac{(\hat a_i^2+4)-\hat a_i^2}{4}
    =1.
$$
Equivalently,
$$
    \widehat{\boldsymbol{\xi}}=\mathbf1+\frac{f(\hat \aa)+\hat \aa}{2},
    \qquad
    \widehat{\boldsymbol{\sigma}}=\mathbf1+\frac{f(\hat \aa)-\hat \aa}{2}.
$$
However, they do not satisfy the linear constraints anymore. Indeed, we have that
$$
    \PP \rr=-\PP f(\hat \aa)-\PP\hat \aa,
    \qquad
    \QQ \rr=\QQ f(\hat \aa)-2\QQ\left(\frac{\XX \ss}{\tau'}-\mathbf1\right)-\QQ\hat \aa,
$$
where we used that
$$
    \rr=(\QQ-\PP)f(\hat \aa)-2\QQ\left(\frac{\XX \ss}{\tau'}-\mathbf1\right)-\hat \aa.
$$
Consequently,
$$
    \PP(\widehat{\boldsymbol{\xi}}-\mathbf1)
    =\frac12(\PP f(\hat \aa)+\PP\hat \aa)
    =-\frac12\PP \rr,
$$
and
\begin{align*}
    \QQ\left(\widehat{\boldsymbol{\sigma}}-\frac{\XX \ss}{\tau'}\right)
    &=-\QQ\left(\frac{\XX \ss}{\tau'}-\mathbf1\right)+\frac12\QQ f(\hat \aa)-\frac12\QQ\hat \aa =\frac12\QQ \rr.
\end{align*}
Thus, we can remove these feasibility errors by defining
$$
    {\boldsymbol{\xi}}'=\widehat{\boldsymbol{\xi}}+\dd,
    \qquad
    {\boldsymbol{\sigma}}'=\widehat{\boldsymbol{\sigma}}+\ee,
    \qquad\text{where } \dd=\frac12\PP \rr,\quad \ee=-\frac12\QQ \rr.
$$
However, we must now check that these corrections preserve positivity and
approximate centrality. Since $\PP$ and $\QQ$ are orthogonal projections, we have
$\norm{\dd}_2,\norm{\ee}_2\le\frac12\norm{\rr}_2\le\delta := n^{-5}/2.$ In particular, $|d_i|,|e_i|\le\delta$ for every $i$. To check positivity, first observe that
\begin{align*}
    & \min\{\widehat\xi_i,\widehat\sigma_i\}
    =\frac{\sqrt{\hat a_i^2+4}-|\hat a_i|}{2} =\frac{2}{\sqrt{\hat a_i^2+4}+|\hat a_i|} \ge\frac1{|\hat a_i|+1} \ge\frac1{512n+1},
\end{align*}
where we used that $|\hat a_i|\le\norm{\hat \aa}_2\le512n$.
For $n\ge100$, we have
$\delta\le1/(2(512n+1))$. Therefore,
$$
    \xi_i'
    =\widehat\xi_i+d_i
    \ge\widehat\xi_i-|d_i|
    \ge\frac1{512n+1}-\delta
    \ge\frac1{2(512n+1)}>0.
$$
The same argument proves $\sigma_i'>0$. To show approximate centrality, we calculate
\begin{align*}
    \xi_i'\sigma_i' =(\widehat\xi_i+d_i)(\widehat\sigma_i+e_i) =1+\widehat\xi_i e_i+\widehat\sigma_i d_i+d_ie_i.
\end{align*}
Hence
\begin{align*}
    &|\xi_i'\sigma_i'-1| \le\widehat\xi_i|e_i|
        +\widehat\sigma_i|d_i|
       +|d_i||e_i| \le\delta(\widehat\xi_i+\widehat\sigma_i)+\delta^2\\
    &=\delta\sqrt{\hat a_i^2+4}+\delta^2\le\frac{512n+2}{2n^5}+\frac1{4n^{10}} \le\frac{258}{n^4}
    <0.01.
\end{align*}
Thus,
$$
    0.99\le\xi_i'\sigma_i'\le1.01
    \qquad\text{for every }i.
$$

We now return to the original variables by setting
$$
    \xx^+=\XX{\boldsymbol{\xi}}',\qquad \ss^+=\tau'\XX^{-1}{\boldsymbol{\sigma}}'.
$$
These vectors are positive. Since $\PP({\boldsymbol{\xi}}'-\mathbf1)=0$,
we have $\AA \XX({\boldsymbol{\xi}}'-\mathbf1)=0$, and therefore
$$
    \AA \xx^+
    =\AA \XX{\boldsymbol{\xi}}'
    =\AA \XX\mathbf1+\AA \XX({\boldsymbol{\xi}}'-\mathbf1)
    =\bb.
$$
Similarly, $\QQ\left({\boldsymbol{\sigma}}'-\frac{\XX \ss}{\tau'}\right)=0$ implies that there exists
${\boldsymbol{\lambda}}\in\R^d$ with ${\boldsymbol{\sigma}}'-\frac{\XX \ss}{\tau'}=(\AA \XX)^\top{\boldsymbol{\lambda}}$. Since $\ss=\tau'\XX^{-1}\frac{\XX \ss}{\tau'}$, this gives
$$
    \ss^+-\ss
    =\tau'\XX^{-1}\left({\boldsymbol{\sigma}}'-\frac{\XX \ss}{\tau'}\right)
    =\tau'\AA^\top{\boldsymbol{\lambda}}.
$$
Taking $\yy^+=\yy-\tau'{\boldsymbol{\lambda}}$, we obtain
$$
    \AA^\top \yy^++\ss^+
    =\AA^\top \yy-\tau'\AA^\top{\boldsymbol{\lambda}}+\ss+\tau'\AA^\top{\boldsymbol{\lambda}}
    =\cc.
$$
Thus $(\xx^+,\yy^+,\ss^+)$ is strictly feasible. Moreover,
$$
    x_i^+s_i^+
    =(x_i\xi_i')\left(\frac{\tau'}{x_i}\sigma_i'\right)
    =\tau'\xi_i'\sigma_i',
$$
so
$$
    0.99\tau'\le x_i^+s_i^+\le1.01\tau'.
$$
Define $\tau^+=1.01\tau'=0.909\tau$. The upper bound is then
$x_i^+s_i^+\le\tau^+$, while
$$
    0.99\tau'\ge0.9898\tau'=0.98\tau^+
$$
gives the required lower bound.

The work performed, aside from the oracle call, is dominated by computing and applying the projections, which can be done in $O((d+n)^{\omega+o(1)})$ time.
\end{proof}

\section{The Fixed Point Algorithm}\label{sec:md}
The goal of this section is to provide a complete proof of \Cref{thm:fast_fix_point}. First, we will briefly recap mirror descent, and prove a coordinate mirror descent theorem that will enable our fast fixed-point algorithm. Next, we will state an iterative scheme that finds a fixed point after $\Otil(n^2)$ many coordinate descent iterations. Finally, in \Cref{sec:implementation}, we provide an implementation of the algorithm that runs in $O(n^2 \log^4 n)$ expected time.

\subsection{Coordinate Mirror Descent}
In this section, we prove a coordinate mirror descent theorem. We start with the following definition.
\begin{definition}
The Fenchel conjugate of a function $\Psi:\R^n\rightarrow\R$ is the function $\Psi^*:\R^n\rightarrow\R\cup\{+\infty\}$ defined by
$$
    \Psi^*(\yy)=\sup_{\xx\in\R^n}\bigl(\ip{\yy}{\xx}-\Psi(\xx)\bigr).
$$
\end{definition}
It is not difficult to see that if $\Psi(\xx)=\sum_i\psi(x_i)$, then $\Psi^*(\yy)=\sum_i\psi^*(y_i)$. Next, we need the following lemma.

\begin{lemma}\label{lma:fenchel_facts}
Let $\psi:\R\rightarrow\R$ be differentiable and strictly convex, and suppose that $\psi$ is $\mu$-strongly convex on an interval $I$. Then $\psi^*$ has $1/\mu$-Lipschitz derivative on $\psi'(I)$, meaning that for every $u,v\in\psi'(I)$,
$$
    |(\psi^*)'(u)-(\psi^*)'(v)|
    \le\frac{1}{\mu}|u-v|.
$$
In particular,
$$
    D_{\psi^*}(u,v)\le\frac{1}{2\mu}(u-v)^2.
$$
\end{lemma}
\begin{proof}
Let $u=\psi'(x)$ and $v=\psi'(y)$ for $x,y\in I$.
Strict convexity implies that $x$ is the unique maximizer in the
definition of $\psi^*(u)$, and hence $(\psi^*)'(u)=x$.
Similarly, $(\psi^*)'(v)=y$.

Adding the strong convexity inequalities at $x$ and $y$ gives
$$
    (\psi'(x)-\psi'(y))(x-y)\ge\mu(x-y)^2.
$$
Consequently,
$$
    |(\psi^*)'(u)-(\psi^*)'(v)|
    =|x-y|\le\frac{1}{\mu}|u-v|.
$$
Finally, $\psi'(I)$ is an interval, so integrating along the segment
from $v$ to $u$ yields
$$
    D_{\psi^*}(u,v)
    =\int_0^1
      \bigl((\psi^*)'(v+t(u-v))-(\psi^*)'(v)\bigr)(u-v)\,dt
    \le\int_0^1\frac{t}{\mu}(u-v)^2\,dt
    =\frac{(u-v)^2}{2\mu}.
$$
\end{proof}
Thus, for a separable regularizer $\Psi(\xx)=\sum_i\psi_i(x_i)$, a lower bound $\mu_i$ on the curvature of $\psi_i$ along a primal coordinate interval gives an upper bound $1/\mu_i$ on the smoothness of the corresponding dual coordinate along its image under $\psi_i'$. Additionally, this smoothness lets us bound the dual Bregman divergence by the squared distance between the dual variables.

The second lemma collects some useful identities for the Bregman divergence, which are standard.
\begin{lemma}\label{lma:bregman_facts}
Let $\Psi:\R^n\rightarrow\R$ be differentiable and strictly convex. For every $\aa,\yy,\zz\in\R^n$, we have:
\begin{enumerate}
    \item (Three-point identity):
    $$
        D_\Psi(\aa,\yy)-D_\Psi(\aa,\zz)
        =\ip{\nabla\Psi(\yy)-\nabla\Psi(\zz)}{\yy-\aa}
        -D_\Psi(\yy,\zz).
    $$

    \item (Symmetrized divergence):
    $$
        \ip{\nabla\Psi(\yy)-\nabla\Psi(\zz)}{\yy-\zz} = D_\Psi(\yy,\zz)+D_\Psi(\zz,\yy)
        .
    $$
    
    \item (Duality):
    $$
        D_\Psi(\aa,\zz)
        =D_{\Psi^*}(\nabla\Psi(\zz),\nabla\Psi(\aa)).
    $$
\end{enumerate}
\end{lemma}
\begin{proof}
\begin{enumerate}
    \item By definition,
\begin{align*}
& D_\Psi(\aa,\yy)-D_\Psi(\aa,\zz)
=\big[\Psi(\aa)-\Psi(\yy)-\ip{\nabla\Psi(\yy)}{\aa-\yy}\big]-\big[\Psi(\aa)-\Psi(\zz)-\ip{\nabla\Psi(\zz)}{\aa-\zz}\big]\\
&=\Psi(\zz)-\Psi(\yy)+\ip{\nabla\Psi(\yy)}{\yy-\aa}+\ip{\nabla\Psi(\zz)}{\aa-\zz}.
\end{align*}
On the other hand,
\begin{align*}
& \ip{\nabla\Psi(\yy)-\nabla\Psi(\zz)}{\yy-\aa}-D_\Psi(\yy,\zz) \\
& =\ip{\nabla\Psi(\yy)}{\yy-\aa}-\ip{\nabla\Psi(\zz)}{\yy-\aa}-\Psi(\yy)+\Psi(\zz)+\ip{\nabla\Psi(\zz)}{\yy-\zz}\\
&=\Psi(\zz)-\Psi(\yy)+\ip{\nabla\Psi(\yy)}{\yy-\aa}+\ip{\nabla\Psi(\zz)}{\aa-\zz},
\end{align*}
since $-\ip{\nabla\Psi(\zz)}{\yy-\aa}+\ip{\nabla\Psi(\zz)}{\yy-\zz}=\ip{\nabla\Psi(\zz)}{\aa-\zz}$. This finishes the proof.

\item We calculate,
\begin{align*}
& D_\Psi(\yy,\zz)+D_\Psi(\zz,\yy)
=\big[\Psi(\yy)-\Psi(\zz)-\ip{\nabla\Psi(\zz)}{\yy-\zz}\big]+\big[\Psi(\zz)-\Psi(\yy)-\ip{\nabla\Psi(\yy)}{\zz-\yy}\big]\\
&=\ip{\nabla\Psi(\yy)-\nabla\Psi(\zz)}{\yy-\zz}.
\end{align*}
\item See for example \cite{bauschke1997legendre}.
\end{enumerate}
\end{proof}

Below we state our coordinate mirror descent theorem. The intuition is that we are performing standard coordinate descent in the dual space, where the strong convexity assumptions of $\sigma_i$ on each coordinate turn into a smoothness of $2/\sigma_i$ in the corresponding dual coordinate of $\Psi^*$. The smoothness of the dual coordinate determines the sampling probability of this coordinate; as in standard coordinate descent, we want to sample coordinates with worse smoothness parameter more often, which is why we choose $p_i \propto \sigma_i^{-1}$. When coordinate $i$ is sampled, we take a step of size $\eta / p_i$, so that the expected step remains as $-\eta F(\zz)$.

\begin{theorem}\label{thm:coordinate_md}
Let $F:\R^n\to\R^n$ have a zero $\aa$, and suppose $F$ is $\beta$-co-coercive. Let $\psi_i:\R\to\R$ be differentiable and strictly convex for every $i$, let $\Psi:\R^n\to\R$ be defined by $\Psi(\zz)=\sum_{i=1}^n\psi_i(z_i)$, and let $D_\Psi(\xx,\zz)$ be its Bregman divergence. Assume that $F$ is $\mu$-strongly monotone relative to $D_\Psi$.

Fix $\zz\in\R^n$ and numbers $\sigma_i>0$. Choose $\Lambda\ge\sum_i\sigma_i^{-1}$, set $p_i=\sigma_i^{-1}/\Lambda$, and choose the step size $\eta=\beta/(4\Lambda)$. For each $i$, assume that $\psi_i'(z_i)-\frac{\eta}{p_i}F_i(\zz)$ lies in the range of $\psi_i'$, and let
\[
  \hat z_i=(\psi_i')^{-1}\Big(\psi_i'(z_i)-\frac{\eta}{p_i}\,F_i(\zz)\Big).
\]
Assume further that $\psi_i$ is $\sigma_i/2$-strongly convex on the interval between $z_i$ and $\hat z_i$.

Sample an index $i$ with probability $p_i$. Set $z'_i=\hat z_i$ and for $j \neq i$, keep $z'_j = z_j$. With the remaining probability $1-\sum_i p_i$, set $\zz'=\zz$. Then
\[
  \E{D_\Psi(\aa,\zz')}
  \le
  \Big(1-\frac{\beta\mu}{8\Lambda}\Big)D_\Psi(\aa,\zz)
  -\frac{\beta^2}{16\Lambda}\norm{F(\zz)}_2^2.
\]
\end{theorem}
\begin{proof}
Our starting point is the Bregman three-point identity together with the symmetrized divergence identity from \Cref{lma:bregman_facts}; if coordinate $i$ is selected, we can apply them to get
\begin{align*}
    & D_\Psi(\aa,\zz')-D_\Psi(\aa,\zz)
    =\ip{\nabla\Psi(\zz')-\nabla\Psi(\zz)}{\zz-\aa}+D_\Psi(\zz,\zz') \\
    & =(\psi_i'(\hat{z}_i) - \psi_i'(z_i))(z_i-a_i)
      +D_{\psi_i}(z_i,\hat z_i) = -\frac{\eta}{p_i}F_i(\zz)(z_i-a_i)
      +D_{\psi_i}(z_i,\hat z_i).
\end{align*}

We next bound the last term using the local strong convexity of $\psi_i$, which translates into local smoothness of the Fenchel conjugate. By the duality identity in \Cref{lma:bregman_facts},
$$
    D_{\psi_i}(z_i,\hat z_i)
    =D_{\psi_i^*}\bigl(\psi_i'(\hat z_i),\psi_i'(z_i)\bigr).
$$
Since $\psi_i$ is $\sigma_i/2$-strongly convex on the interval between $z_i$ and $\hat z_i$, \Cref{lma:fenchel_facts} also implies that $\psi_i^*$ is $2/\sigma_i$-smooth on the interval between their duals $\psi_i'(\hat z_i)$ and $\psi_i'(z_i)$. Consequently,
$$
    D_{\psi_i}(z_i,\hat z_i) = D_{\psi_i^*}\bigl(\psi_i'(\hat z_i),\psi_i'(z_i)\bigr) 
    \le\frac{1}{\sigma_i}
        \bigl|\psi_i'(\hat z_i)-\psi_i'(z_i)\bigr|^2
    =\frac{\eta^2}{p_i^2\sigma_i}F_i(\zz)^2.
$$
Taking expectations over the selected coordinate, we obtain
\begin{align*}
    \E{D_\Psi(\aa,\zz')}
    &\le D_\Psi(\aa,\zz)-\eta\ip{F(\zz)}{\zz-\aa}
        +\eta^2\sum_i\frac{F_i(\zz)^2}{p_i\sigma_i} \\
    &=D_\Psi(\aa,\zz)-\eta\ip{F(\zz)}{\zz-\aa}
        +\eta^2\Lambda\norm{F(\zz)}_2^2,
\end{align*}
where we used $p_i\sigma_i=1/\Lambda$.

Finally, since $F(\aa)=0$, relative strong monotonicity applied to $(\aa,\zz)$ gives $\ip{F(\zz)}{\zz-\aa}\ge\mu D_\Psi(\aa,\zz)$, while co-coercivity gives $\ip{F(\zz)}{\zz-\aa}\ge\beta\norm{F(\zz)}_2^2$. Averaging these two bounds yields
$$
    \ip{F(\zz)}{\zz-\aa}
    \ge\frac{\mu}{2}D_\Psi(\aa,\zz)
       +\frac{\beta}{2}\norm{F(\zz)}_2^2.
$$
Putting everything together,
$$
    \E{D_\Psi(\aa,\zz')}
    \le
    \Big(1-\frac{\eta\mu}{2}\Big)D_\Psi(\aa,\zz)
    -\Big(\frac{\eta\beta}{2}-\eta^2\Lambda\Big)
        \norm{F(\zz)}_2^2.
$$
Substituting $\eta=\beta/(4\Lambda)$ proves the claim.
\end{proof}
\subsection{Overview of the Algorithm}\label{sec:our_alg}
Our goal is to use the coordinate mirror descent idea from \Cref{thm:coordinate_md} to obtain an iterative algorithm that takes only $O(n^2\log n)$ iterations, where each iteration needs the value $F_i(\zz)$ of just a single coordinate $i$ at the current iterate $\zz$. Here $F(\zz)=\zz-\HH f(\zz)-\hh$, and we write $\rr=\HH f(\zz)+\hh-\zz=-F(\zz)$ for the residual.

As discussed in the technical overview, we use the separable regularizer
$$
    \psi(t)=\frac{\abs t}{2}-\log\Big(1+\frac{\abs t}{2}\Big),
    \qquad
    \Psi(\zz)=\sum_{i=1}^n\psi(z_i),
$$
whose curvature $\psi''(t)=(2+\abs t)^{-2}$ matches the local contraction of $f$ up to a constant factor. In every iteration, we assume access to a procedure $\textsc{SampleCoordinate}()$, which samples a coordinate $i$ with probability $w_i/\Lambda$, where
$$
    w_i=(2+\abs{z_i})^2+r_i^2
$$
and $\Lambda=\Theta(n^2)$ is a fixed normalization. With the remaining probability, the iteration leaves $\zz$ unchanged. The sampled coordinate takes the step $z_i\gets(\psi')^{-1}\big(\psi'(z_i)+r_i/(8w_i)\big)$. Afterwards, the procedure $\textsc{Cleanup}$ shrinks entries in buckets that violate the size invariant, so that the iterates remain in a region where $\sum_iw_i\le\Lambda$. The magnitude buckets we use are defined by
$$
    B_0=\{i:|z_i|<2\},
    \qquad
    B_j=\{i:2^j\le |z_i|<2^{j+1}\}
    \quad(j\ge1).
$$
See \Cref{alg:rcmd} and \Cref{alg:cleanup} for pseudocode. In \Cref{sec:implementation}, we provide implementations of the required data structures such that the algorithm runs in $\Otil(n^2)$ time. 

We remark (see \Cref{lma:psi_facts}) that the step $(\psi')^{-1}\bigl(\psi'(z_i)+r_i/(8w_i)\bigr)$ can be explicitly computed as $$z_i' = \frac{
    \dfrac{2z_i}{2+|z_i|}+\dfrac{r_i}{2w_i}
}{
    1-\left|
        \dfrac{z_i}{2+|z_i|}+\dfrac{r_i}{4w_i}
    \right|
}.$$

\begin{algorithm}[H]
\caption{Coordinate Mirror Descent}
\label{alg:rcmd}
\begin{algorithmic}[1]
\Require $\HH,\hh$ satisfying the assumptions of
         \Cref{thm:fast_fix_point}
\State $\Lambda\gets2^{24}n^2$;
       \quad $K\gets\lceil\log_2(360n)\rceil$
\State $L\gets
    \left\lceil
        8\Lambda\log\!\left(64n^{11}(2+320n)^2\right)
    \right\rceil$
\State $\zz\gets \veczero \in\R^n$
\State $B_0\gets[n]$;
       \quad $B_1,\ldots,B_{K-1}\gets\emptyset$
\State \Call{InitializeDataStructures}{$\HH, \hh, K$}
\For{$k=0,\ldots,L-1$}
    \State $I\gets\Call{SampleCoordinate}{}()$
           \Comment{Return $i$ with probability $w_i / {\Lambda}$, else $\perp$}
    \If{$I\ne\perp$}
        \State $i\gets I$
        \State $r_i\gets\Call{GetResidual}{i}$\label{line:get-residual}
               \Comment{Return $(\HH f(\zz)+\hh-\zz)_i$ exactly}
        \State $w_i\gets(2+|z_i|)^2+r_i^2$
        \State $z_i'\gets
            (\psi')^{-1}\bigl(\psi'(z_i)+r_i/(8w_i)\bigr)$
            \label{line:coordinate-step}
        \State \Call{UpdateCoordinate}{$i,z_i'$}\label{line:update-coordinate}
               \Comment{Set $z_i\gets z_i'$ and maintain its bucket}
        \State \Call{Cleanup}{}()
               \label{line:cleanup}
    \EndIf
\EndFor
\State \Return $\zz$
\end{algorithmic}
\end{algorithm}

\begin{algorithm}[H]
\caption{\textsc{Cleanup}$()$}
\label{alg:cleanup}
\begin{algorithmic}[1]
\While{there exists $j$ with $2^j|B_j|>160n$}
    \State $j\gets\max\{q:2^q|B_q|>160n\}$
           \Comment{The largest violated scale}
    \State $B_j^{\mathrm{copy}}\gets$
           a copy of the indices currently in $B_j$
    \For{$i\in B_j^{\mathrm{copy}}$}
        \State \Call{UpdateCoordinate}{$i,z_i/3$}
               \Comment{Shrink the coordinate and maintain its bucket}
    \EndFor
\EndWhile
\end{algorithmic}
\end{algorithm}

\subsection{Convergence Analysis}\label{sec:convergence}
We are now ready to analyze the convergence of \Cref{alg:rcmd}. The goal is to show that, after $L=O(n^2\log n)$ iterations, the final iterate $\zz$ satisfies
$$
    \E{\norm{\HH f(\zz)+\hh-\zz}_2}\le n^{-5}/4.
$$
Throughout this section, we use the assumptions $\norm{\HH}_2\le1$, $\norm{\hh}_2\le n$, and $\norm{\aa}_1\le n$. Write $\zz_k$ for the iterate after $k$ iterations, including cleanup, and let $\rr_k=\HH f(\zz_k)+\hh-\zz_k=-F(\zz_k)$. Thus, iteration $k$ starts at $\zz_k$ and produces $\zz_{k+1}$.

To recap, we defined the coordinatewise regularizer as $\psi(t)=\frac{\abs t}2-\log\Big(1+\frac{\abs t}2\Big)$ and set $\Psi(\zz)=\sum_{i=1}^n\psi(z_i)$. We start by collecting some facts about $\psi$.

\begin{lemma}\label{lma:psi_facts}
\leavevmode
\begin{enumerate}[label=(\roman*)]
    \item $\psi$ is even and twice continuously differentiable, and $\psi(0)=\psi'(0)=0$. Moreover $0\le\psi(t)\le\abs t/2$.
    \item Its derivative and second derivative are
    $$
        \psi'(t)=\frac{t}{2(2+\abs t)},
        \qquad
        \psi''(t)=\frac1{(2+\abs t)^2}>0.
    $$
    \item The map $\psi'$ is a strictly increasing bijection from $\R$ onto $(-1/2,1/2)$, with
    \begin{equation}\label{eq:theta-inv}
    \begin{aligned}
        (\psi')^{-1}(y)&=\frac{4y}{1-2\abs y},\\
        2+\abs{(\psi')^{-1}(y)}&=\frac1{\frac12-\abs y},\\
        \big((\psi')^{-1}\big)'(y)&=\big(2+\abs{(\psi')^{-1}(y)}\big)^2.
    \end{aligned}
    \end{equation}
    Equivalently, $\frac12-\abs{\psi'(t)}=1/(2+\abs t)$.
\end{enumerate}
\end{lemma}

\begin{proof}
For $t>0$, direct differentiation gives $\psi'(t)=\frac12-\frac1{2+t}=\frac{t}{2(2+t)}$ and $\psi''(t)=(2+t)^{-2}$. The formulas for $t<0$ follow by symmetry, and extend to $t=0$ by taking the limit. The bounds on $\psi$ follow from $0\le\log(1+x)\le x$ for $x\ge0$.

Since $\psi''>0$ and $\psi'(t)$ tends to $\pm1/2$ as $t$ tends to $\pm\infty$, $\psi'$ is a strictly increasing bijection onto $(-1/2,1/2)$. Solving $y=\psi'(t)$ gives the inverse formula, and the remaining identities follow by substitution and differentiation.
\end{proof}

The next lemma shows why we chose $\psi$ this way: with respect to $D_{\Psi}$, $F$ is $2$-strongly monotone. Additionally, $F$ is $1/2$-co-coercive.

\begin{lemma}\label{lma:F_strong_monotone}
For every $\zz,\yy\in\R^n$, we have
$$
    \ip{F(\zz)-F(\yy)}{\zz-\yy}
    \ge2\bigl(D_\Psi(\zz,\yy)+D_\Psi(\yy,\zz)\bigr)
       +\frac12\norm{F(\zz)-F(\yy)}_2^2.
$$
In particular, $F$ is $1/2$-co-coercive, as well as $2$-strongly monotone with respect to $D_\Psi$.
\end{lemma}
\begin{proof}
Write $\Phi(\zz)=\HH f(\zz)+\hh$, so that $F=\II-\Phi$, and fix $\zz,\yy\in\R^n$. Since $\Phi(\zz)-\Phi(\yy)=(\zz-\yy)-(F(\zz)-F(\yy))$, expanding the square gives
$$
    \norm{\Phi(\zz)-\Phi(\yy)}_2^2
    =\norm{\zz-\yy}_2^2-2\ip{F(\zz)-F(\yy)}{\zz-\yy}+\norm{F(\zz)-F(\yy)}_2^2 .
$$
Rearranging, we obtain the important identity
\begin{equation}\label{eq:mono-identity}
    \ip{F(\zz)-F(\yy)}{\zz-\yy}
    =\frac12\Big(\norm{\zz-\yy}_2^2-\norm{\Phi(\zz)-\Phi(\yy)}_2^2\Big)
    +\frac12\norm{F(\zz)-F(\yy)}_2^2 .
\end{equation}
Since $\norm{\HH}_2\le1$, we have $\norm{\Phi(\zz)-\Phi(\yy)}_2=\norm{\HH(f(\zz)-f(\yy))}_2\le\norm{f(\zz)-f(\yy)}_2$, and hence
$$
    \ip{F(\zz)-F(\yy)}{\zz-\yy}
    \ge\frac12\sum_{i=1}^n\Big[(z_i-y_i)^2-\big(f(z_i)-f(y_i)\big)^2\Big]
    +\frac12\norm{F(\zz)-F(\yy)}_2^2 .
$$

It remains to lower bound each summand. Fix two scalars $s,t$. The summand is symmetric in $s$ and $t$ and vanishes for $s=t$, so we may assume $s<t$. By the fundamental theorem of calculus and Cauchy--Schwarz,
$$
    \big(f(t)-f(s)\big)^2
    =\Big(\int_s^tf'(u)\,du\Big)^2
    \le(t-s)\int_s^tf'(u)^2\,du ,
$$
and therefore
$$
    (t-s)^2-\big(f(t)-f(s)\big)^2
    \ge(t-s)\int_s^t\big(1-f'(u)^2\big)\,du .
$$
By \eqref{eq:f-derivative} and \Cref{lma:psi_facts}, for every $u\in\R$,
$$
    1-f'(u)^2=\frac{4}{u^2+4}\ge\frac{4}{(2+\abs u)^2}=4\psi''(u),
$$
where we used $u^2+4\le(2+\abs u)^2$. Consequently,
$$
    (t-s)^2-\big(f(t)-f(s)\big)^2
    \ge4(t-s)\int_s^t\psi''(u)\,du
    =4(t-s)\big(\psi'(t)-\psi'(s)\big)
    =4\big(D_\psi(t,s)+D_\psi(s,t)\big),
$$
where the last equality is the symmetrized divergence identity from \Cref{lma:bregman_facts}, applied to $\psi$.

Applying this bound with $t=z_i$ and $s=y_i$ for every $i$, and using that $\Psi$ is separable, so that $D_\Psi(\zz,\yy)=\sum_iD_\psi(z_i,y_i)$, we obtain
$$
    \ip{F(\zz)-F(\yy)}{\zz-\yy}
    \ge2\bigl(D_\Psi(\zz,\yy)+D_\Psi(\yy,\zz)\bigr)
       +\frac12\norm{F(\zz)-F(\yy)}_2^2 .
$$

Finally, since $\psi$ is convex, both Bregman divergences are nonnegative. Dropping them shows that $F$ is $1/2$-co-coercive. Dropping instead $D_\Psi(\yy,\zz)$ and the last term gives $\ip{F(\zz)-F(\yy)}{\zz-\yy}\ge2D_\Psi(\zz,\yy)$, i.e.\ $F$ is $2$-strongly monotone with respect to $D_\Psi$.
\end{proof}

Next, we show that our coordinate updates are well-defined and satisfy the interval strong convexity assumption of \Cref{thm:coordinate_md}.

\begin{lemma}\label{lma:coordinate-step}
Let $\zz\in\R^n$, let $\rr=\HH f(\zz)+\hh-\zz$, and set $w_i=(2+|z_i|)^2+r_i^2$ and $\sigma_i=w_i^{-1}$. Then, for every $i \in [n]$, the point
$$
    \hat z_i
    =(\psi')^{-1}\Big(\psi'(z_i)+\frac{r_i}{8w_i}\Big)
$$
is well-defined, and $\psi$ is $(2+|z_i|)^{-2}/2 \geq \sigma_i/2$-strongly convex on the interval between $z_i$ and $\hat z_i$. 
\end{lemma}

\begin{proof}
By \Cref{lma:psi_facts}, we have that $1/2-\abs{\psi'(z_i)}=1/(2+\abs{z_i})$, i.e., the distance of $\psi'(z_i)$ to the boundary is given by $1/(2+\abs{z_i})$. Using $w_i=(2+|z_i|)^2+r_i^2 \ge2(2+|z_i|)|r_i|$, the dual step satisfies
$$
    \left|\frac{r_i}{8w_i}\right|
    \le\frac1{16(2+|z_i|)}.
$$
Thus, the step uses at most a $1/16$ fraction of the available distance to the boundary. To spell it out:
\begin{align*}    
\frac12 - \left|\psi'(z_i) + \frac{r_i}{8 w_i}\right| \geq \frac12 - \left|\psi'(z_i)\right| - \left|\frac{r_i}{8w_i}\right| \geq \frac{1}{2+|z_i|} - \frac{1}{16(2+|z_i|)} \geq \frac{15}{16} \frac{1}{2+|z_i|}.
\end{align*}

In particular, the new dual coordinate remains inside $(-1/2,1/2)$, so $\hat z_i$ is well-defined. Since $\psi'$ is increasing, every $t$ between $z_i$ and $\hat z_i$ maps to a point on the dual update interval. Consequently,
$$
    \frac12-|\psi'(t)|
    \ge\frac{15}{16(2+|z_i|)} \quad \text{for every $t$ between $z_i$ and $\hat{z}_i$}.
$$
Using \Cref{lma:psi_facts} again, we obtain
$$
    \psi''(t)
    =\Big(\frac12-|\psi'(t)|\Big)^2
    \ge\frac{225}{256(2+|z_i|)^2}
    \ge\frac{\sigma_i}{2} \quad \text{for every $t$ between $z_i$ and $\hat{z}_i$}.
$$
This proves the required strong convexity along the entire interval.
\end{proof}

We next show that cleanup (\Cref{alg:cleanup}) keeps the iterates suitably bounded. Recall that we use buckets $B_j =\{i:2^j\le|z_i|<2^{j+1}\}$ for $j\ge1$, and $B_0 = \{i:0\le|z_i|<2\}$. By construction, cleanup enforces $2^j|B_j(\zz)|\le160n$ for every such bucket.

\begin{lemma}\label{lma:iterate-bounds}
At every iteration, after cleanup, we have $|z_{k,i}|\le320n$ for every $i$. Moreover, for every $s\ge1$,
$$
    \bigl|\{i:|z_{k,i}|\ge s\}\bigr|\le\frac{640n}{s}.
$$ We also have
$$
    \norm{\zz_k}_1
    \le 320n\log_2(320n),
    \qquad
    \norm{\zz_k}_2\le512n,
    \qquad
    \norm{\rr_k}_2\le1025n.
$$
Consequently, the fixed choice $\Lambda=2^{24}n^2$ satisfies
$$
    \sum_i(2+|z_{k,i}|)^2+\norm{\rr_k}_2^2\le\Lambda
    \qquad\text{and}\qquad
    \Lambda-\sum_i(2+|z_{k,i}|)^2\ge4\norm{\rr_k}_2^2
$$
at every iteration. Finally, right after a coordinate step and before cleanup, every coordinate has absolute value less than $344n$.
\end{lemma}

\begin{proof}
First, cleanup terminates: shrinking an entire bucket $B_j$ moves all its coordinates to scales strictly below $j$. Since cleanup always chooses the largest violated scale, the processed scales strictly decrease. Note also that after cleanup, every nonempty bucket satisfies $2^j\le160n$, since otherwise $2^j|B_j(\zz_k)|>160n$. In particular, every coordinate has absolute value at most $320n$.

For the claimed tail bound, fix $s\ge1$. Every coordinate with magnitude at least $s$ belongs to a bucket of scale at least $\lfloor\log_2s\rfloor$. Consequently, the cleanup invariant gives
\begin{align*}
    \bigl|\{i:|z_{k,i}|\ge s\}\bigr| \le\sum_{j\ge\lfloor\log_2s\rfloor}|B_j(\zz_k)|\le160n\sum_{j\ge\lfloor\log_2s\rfloor}2^{-j}=\frac{320n}{2^{\lfloor\log_2s\rfloor}}\le\frac{640n}{s}.
\end{align*}

For the $\ell_1$ norm bound, note that coordinates with absolute value less than $2$ contribute at most $2n$ to the $\ell_1$ norm. Every other bucket contributes at most $2^{j+1}|B_j(\zz_k)|\le320n$, and there are at most $\lfloor\log_2(160n)\rfloor$ such scales, since every nonempty bucket satisfies $2^j\le160n$. Hence $\norm{\zz_k}_1\le2n+320n\log_2(160n)\le320n\log_2(320n)$.

For the squared Euclidean norm, a geometric sum over the scales gives
\begin{align*}
    \norm{\zz_k}_2^2 \le n+\sum_{j\ge0}2^{2(j+1)}|B_j(\zz_k)|\le n+640n\sum_{j=0}^{\lfloor\log_2(160n)\rfloor}2^j\le n+204800n^2
    \le(512n)^2.
\end{align*}
Since $|f(t)|\le|t|$, we also have
$$
    \norm{\rr_k}_2
    \le\norm{\HH f(\zz_k)}_2+\norm{\hh}_2+\norm{\zz_k}_2
    \le2\norm{\zz_k}_2+n
    \le1025n.
$$
Finally, using $(2+|t|)^2\le8+2t^2$, we obtain
\begin{align*}
    \sum_{i=1}^n(2+|z_{k,i}|)^2+4\norm{\rr_k}_2^2\le8n+2\norm{\zz_k}_2^2+4\norm{\rr_k}_2^2\le(8+2\cdot512^2+4\cdot1025^2)n^2
    <2^{24}n^2,
\end{align*}
which implies both claimed bounds on $\Lambda$. The initial iterate $\zz_0=0$ trivially satisfies the same bounds.

For the bound before cleanup, let $\hat z_i$ be the result of a coordinate step from a coordinate with $|z_i|\le320n$. The proof of \Cref{lma:coordinate-step} shows $\frac12-|\psi'(\hat z_i)|\ge\frac{15}{16(2+|z_i|)}$, so by \Cref{lma:psi_facts},
$$
    2+|\hat z_i|=\frac1{\frac12-|\psi'(\hat z_i)|}\le\frac{16}{15}(2+320n)<344n+2.
$$

\end{proof}

Finally, we show that cleanup does not destroy progress. In fact, its potential decrease pays separately for every coordinate it shrinks.

\begin{lemma}\label{lma:cleanup-decrease}
Fix $\zz\in\R^n$ and a violated bucket $B_j(\zz)$, meaning that $2^j|B_j(\zz)|>160n$. Let $\zz'$ agree with $\zz$ outside the captured bucket $B_j(\zz)$, and set $z'_i=z_i/3$ for every $i\in B_j(\zz)$. Then
$$
    D_\Psi(\aa,\zz')\le D_\Psi(\aa,\zz)-\frac{|B_j(\zz)|}{100}.
$$
Consequently, a cleanup call performing $C$ coordinate shrinkages, counting multiplicity, decreases the potential by at least $C/100$.
\end{lemma}

\begin{proof}
For $u\ge0$, let $P(u)=D_\psi(0,u)=-\psi(u)+\psi'(u)u$ be the Bregman divergence of $u$ to the origin. Plugging in the definitions yields $P(u)=\log(1+u/2)-u/(2+u)$, i.e., $P(u)\sim\log u$ as $u\to\infty$. We can also calculate
\begin{align*}
& D_{\psi}(a_i,z_i)-D_{\psi}(a_i,z_i')\\
& = \left(\psi(a_i)-\psi(z_i)-\psi'(z_i)(a_i-z_i)\right)
    -\left(\psi(a_i)-\psi(z_i')-\psi'(z_i')(a_i-z_i')\right)\\
& = \psi(z_i')+\psi'(z_i')(a_i-z_i')
    -\psi(z_i)-\psi'(z_i)(a_i-z_i)\\
& = a_i(\psi'(z_i')-\psi'(z_i))+P(|z_i|)-P(|z_i'|).
\end{align*}

Thus, we can decompose the difference between the potential at the old and new point into two parts: $P(|z_i|)-P(|z_i'|)$, which measures the potential difference to the origin; as well as an extra term $a_i(\psi'(z_i')-\psi'(z_i))$. From a first-order approximation, we expect the absolute value of the latter term to look roughly like $|a_i|\,|z_i'-z_i|\psi''(|z_i|)=|a_i|\,|z_i'-z_i|/(2+|z_i|)^2\approx |a_i|/(2+|z_i|)$. Whereas we expect the former part to look roughly like $\log(|z_i|)-\log(|z_i'|)=\log 3$. Next, we turn these heuristics into quantitative bounds on both terms.

First, note that $P$ is increasing on $[0,\infty)$, as $P'(u)=u/(2+u)^2$. For $u\ge1$, we therefore have
\begin{align*}
    P(u)-P(u/3)
    &\ge P(u)-P(u/2)\\
    &=\log\Big(1+\frac{u}{u+4}\Big)
      -\frac{2u}{(u+2)(u+4)}\\
    &\ge\frac{u^2}{2(u+2)(u+4)}
    \ge\frac1{30},
\end{align*}
where we used $\log(1+x)\ge x/(1+x)$ for $x\ge0$.

Second, the explicit derivative formula in \Cref{lma:psi_facts} gives
$$
    |\psi'(z_i)-\psi'(z_i/3)|
    =\frac{(2/3)|z_i|}{(2+|z_i|/3)(2+|z_i|)}
    \le\frac{2}{|z_i|}
    \le\frac2{2^j},
$$
where in the last inequality we used that $i\in B_j$.

Summing over the captured bucket, we obtain
\begin{align*}
    D_\Psi(\aa,\zz)-D_\Psi(\aa,\zz')
    &\ge\frac{|B_j|}{30}
       -\frac2{2^j}\sum_{i\in B_j}|a_i|\\
    &\ge\frac{|B_j|}{30}-\frac{2n}{2^j}\\
    &>\frac{|B_j|}{30}-\frac{|B_j|}{80}
    \ge\frac{|B_j|}{100},
\end{align*}
where in the second line we used the assumption that $\norm{\aa}_1\le n$, and in the third line that $|B_j|2^j>160n$, i.e., that $1/2^j<|B_j|/(160n)$. The bound for a full cleanup call now follows by summing over all affected buckets.
\end{proof}

We can now put all previous statements together to prove the main theorem of this section, which shows that in order to get to inverse polynomially small residual accuracy, $O(n^2 \log n)$ many iterations of coordinate mirror descent suffice. Along the way, we also prove bounds on the expectation of $\sum_k \norm{\rr_k}_2^2$ and the total number of coordinate shrinkages performed by cleanup, denoted by $\sum_k C_k$; these bounds will be important for the runtime analysis in \Cref{sec:implementation}.

\begin{theorem}\label{thm:rcmd-convergence}
For $k=0,\ldots,L-1$, let $C_k$ count the coordinate shrinkages performed by cleanup in iteration $k$, counting multiplicity. Then
$$
    \E{D_\Psi(\aa,\zz_{k+1})\mid \zz_k}
    \le\Big(1-\frac1{8\Lambda}\Big)D_\Psi(\aa,\zz_k)
       -\frac{\norm{\rr_k}_2^2}{64\Lambda}
       -\frac1{100}\E{C_k\mid \zz_k}.
$$
Starting from $\zz_0=0$ and terminating after $L$ iterations, we have
$$
    \E{D_\Psi(\aa,\zz_L)}\le\frac n2e^{-L/(8\Lambda)},
    \qquad
    \E{\norm{\rr_L}_2^2}
    \le4n(2+320n)^2e^{-L/(8\Lambda)}.
$$
In particular, choosing
$$
    L=
    \left\lceil
        8\Lambda\log\!\left(64n^{11}(2+320n)^2\right)
    \right\rceil
$$
guarantees $\E{\norm{\rr_L}_2}\le n^{-5}/4$, using $O(n^2\log n)$ iterations.

Moreover, over the entire run,
\par\noindent
\begin{minipage}{0.55\linewidth}
\begin{equation}\label{eq:residual-budget}
    \E{\sum_{k=0}^{L-1}\frac{\norm{\rr_k}_2^2}{\Lambda}}
    \le32n,
\end{equation}
\end{minipage}\hfill
\begin{minipage}{0.43\linewidth}
\begin{equation}\label{eq:cleanup-budget}
    \E{\sum_{k=0}^{L-1}C_k}\le50n.
\end{equation}
\end{minipage}\par
\end{theorem}

\begin{proof}
Fix the current iterate $\zz_k$, and let $\hat \zz$ denote the point after the coordinate update but before cleanup, i.e., the point after Line~\ref{line:update-coordinate} but before Line~\ref{line:cleanup} of \Cref{alg:rcmd} gets executed. By \Cref{lma:iterate-bounds}, the sampling probabilities sum to at most one. By \Cref{lma:coordinate-step}, the updates are well-defined and satisfy the required interval strong convexity bounds. Finally, \Cref{lma:F_strong_monotone} bounds the co-coercivity and relative strong monotonicity as $\beta=1/2$ and $\mu=2$, respectively.

We may therefore apply \Cref{thm:coordinate_md}, giving
$$
    \E{D_\Psi(\aa,\hat \zz)\mid \zz_k}
    \le\Big(1-\frac1{8\Lambda}\Big)D_\Psi(\aa,\zz_k)
       -\frac{\norm{\rr_k}_2^2}{64\Lambda}.
$$
By \Cref{lma:cleanup-decrease}, cleanup decreases the potential by at least $C_k/100$. Taking expectations proves the one-step bound.

Dropping the last two negative terms and iterating gives
$$
    \E{D_\Psi(\aa,\zz_L)}
    \le\Big(1-\frac1{8\Lambda}\Big)^L D_\Psi(\aa,0)
    \le e^{-L/(8\Lambda)}D_\Psi(\aa,0).
$$
Since $\psi(0)=\psi'(0)=0$, \Cref{lma:psi_facts} gives $D_\Psi(\aa,0)=\Psi(\aa)\le\norm{\aa}_1/2\le n/2$.

To convert this potential bound into a residual bound, note that $|a_i|\le n$ and, by \Cref{lma:iterate-bounds}, $|z_{L,i}|\le320n$. Thus, \Cref{lma:psi_facts} implies that $\psi$ has curvature at least $(2+320n)^{-2}$ along every interval between these coordinates. Consequently,
$$
    D_\Psi(\aa,\zz_L)
    \ge\frac{\norm{\zz_L-\aa}_2^2}{2(2+320n)^2}.
$$
Also, since $F(\aa)=0$, $f$ is $1$-Lipschitz, and $\norm{\HH}_2\le1$,
$$
    \norm{\rr_L}_2
    \le\norm{F(\zz_L)}_2
    \le2\norm{\zz_L-\aa}_2.
$$
Combining these bounds gives
$$
    \E{\norm{\rr_L}_2^2}
    \le8(2+320n)^2\E{D_\Psi(\aa,\zz_L)}
    \le4n(2+320n)^2e^{-L/(8\Lambda)}.
$$
For the stated choice of $L$, this gives
$$
    \E{\norm{\rr_L}_2^2}
    \le\frac{4n(2+320n)^2}{64n^{11}(2+320n)^2}
    =\frac{n^{-10}}{16}.
$$
The claimed accuracy follows from
$\E{\norm{\rr_L}_2}\le\sqrt{\E{\norm{\rr_L}_2^2}}\le n^{-5}/4$.

Finally, taking expectations in the one-step bound and summing over all iterations yields
$$
    \frac1{64}\E{\sum_{k=0}^{L-1}\frac{\norm{\rr_k}_2^2}{\Lambda}}
    +\frac1{100}\E{\sum_{k=0}^{L-1}C_k}
    \le D_\Psi(\aa,\zz_0)-\E{D_\Psi(\aa,\zz_L)}\le\frac n2.
$$
This proves the remaining bounds.
\end{proof}

\subsection{Implementation in $\Otil(n^2)$ time}\label{sec:implementation}
In the previous section, we have shown that \Cref{alg:rcmd} terminates in $O(n^2 \log n)$ iterations with a highly accurate solution. However, we have not yet discussed how to implement the procedures $\textsc{SampleCoordinate}()$, $\textsc{GetResidual}(i)$, and $\textsc{UpdateCoordinate}(i, z_i')$ from \Cref{alg:rcmd}. In this section we provide implementations such that the full algorithm runs in expected time $O(n^2\log^4 n)$. We achieve this using data structures described in \Cref{sec:data_structures}. See \Cref{alg:auxiliary-procedures} for pseudocode of the implementations. Together with the guarantees from
\Cref{thm:rcmd-convergence}, this will prove  \Cref{thm:fast_fix_point}.

\subsubsection{Data Structures}\label{sec:data_structures}
Here, we collect the data structures that we will need for our algorithm. We start with a basic weighted sampler data structure.
\begin{theorem}[Weighted sampler \cite{weighted_sampler, devroye2006nonuniform}]\label{thm:weighted_sampler}
For every $d\ge1$ there is a data structure storing nonnegative numbers $w_1,\dots,w_d$. It supports the following operations:
\begin{itemize}[leftmargin=2em]
  \item $\textsc{Init}(w)$ in time $O(d)$;
  \item $\textsc{Update}(i,x)$: set $w_i\gets x\ge0$, in time $O(\log(d))$;
  \item $\textsc{Sum}()$: return $\sum_j w_j$, in time $O(1)$;
  \item $\textsc{Sample}()$: if $\sum_jw_j>0$, return an index $i$ with probability exactly $w_i/\sum_jw_j$; runs in time $O(\log(d))$.
\end{itemize}
\end{theorem}

Next, we need the following more involved sampler. See \cite[Lemma~B.3 of the arXiv version]{mdp} for a generalization of the theorem below. For completeness, we provide a self-contained proof in \Cref{app:residual-sampler}. In the theorem below, an adaptive adversary may choose each $\textsc{Update}$
operation based on all previously returned sampling outcomes, but has
no access to the internal state or randomness of the data structure.
\begin{theorem}[Residual Sampler \cite{mdp}]\label{thm:residual-sampler}
Fix $\HH\in\R^{n\times n}$ and $\hh\in\R^n$, and let $f(t)=\sqrt{t^2+4}-2$. There is a randomized data structure maintaining $\zz\in\R^n$, initially zero, supporting the following operations:
\begin{enumerate}
    \item $\textsc{Update}(i,z_i')$: replaces $z_i$ by $z_i'$; takes 
    time $O(\log^3(n))$.
    \item $\textsc{Sample}(U)$: For $\rr=\HH f(\zz)+\hh-\zz$, if $U \geq 4\norm{\rr}_2^2$, return an index $I \in\{1,\dots,n\} \cup \setof{\perp}$ such that, conditional on all previous history:
    $$
    \Pr[I=i]=\frac{r_i^2}{U}.
    $$
    With the remaining probability $1- \norm{\rr}_2^2 / U$ it returns nothing (denoted by $I = \perp$). The operation takes expected time $O(n \log^4 n \cdot {\norm{\rr}_2^2}/U)$\footnote{Technically, the procedure takes time $O(\log^4 n + n \log^4 n \cdot {\norm{\rr}_2^2}/U)$; however, this distinction will not be important for our running time bounds.}.
\end{enumerate}
The data structure supports up to $O(n^3)$ interleaved update and query
calls. Initialization takes time $O(n^2 \log^4 n)$. The algorithm is correct with probability at least $1-n^{-10}$ against an adaptive adversary.
\end{theorem}
Finally, we introduce our row query data structure. In our fast implementation of \Cref{alg:rcmd}, the labels $\ell(j)$ will correspond to $\lfloor \log_2 \max\{1, |z_j|\} \rfloor$.
\begin{theorem}[Labeled row-query structure]\label{thm:rq}
Let $\HH\in\R^{n\times n}$ be a matrix, and let $1 \leq K\leq n$. There is a data structure that maintains a vector $\xx\in\R^n$ and a \emph{label} $\ell(j)\in\{0,\dots,K-1\}$ for every $j\in[n]$, and supports the following operations.
\begin{itemize}[leftmargin=2em]
  \item $\textsc{Init}(\HH, K)$: Initializes the data structure. Sets $\xx=0$ and all labels to $0$; takes time $O(n)$.
  \item $\textsc{Query}(i)$: return $(\HH \xx)_i$ exactly; takes time $O(K + \abs{\cL_{\ge\ell(i)}})$.
  \item $\textsc{SetValue}(i,\xi)$: set $x_i\gets\xi$; takes time $O(K+\abs{\cL_{>\ell(i)}})$.
  \item $\textsc{SetLabel}(i,c)$: set $\ell(i)\gets c$; takes time $O(K+\abs{\cL_{[p,q]}})$, where $p=\min(\ell(i),c)$ and $q=\max(\ell(i),c)$.
\end{itemize}
Here $\cL_S=\{j\in[n]:\ell(j)\in S\}$ refers to the labels at the time of the call, and we abbreviate $\cL_{\ge\ell}=\cL_{\{\ell,\dots,K-1\}}$, $\cL_{>\ell}=\cL_{\ge\ell+1}$. $\cL_{[p,q]}=\cL_{\{p,\dots,q\}}$.
\end{theorem}
\begin{proof}
The idea is to explicitly maintain the contribution of coordinates with
smaller labels, while coordinates with larger labels are visited on demand only upon query. When a label changes, only the coordinates in the crossed layers need to be considered.

For every coordinate $i$, we maintain the cached sum
\begin{equation}\label{eq:cache_invariant}
    s_i=\sum_{j:\,\ell(j)<\ell(i)}H_{ij}x_j.
\end{equation}
In addition to $\xx$, the labels, and the cached sums, we store one doubly linked list for each label, containing the coordinates with that label. Each coordinate stores a pointer to its list entry. Thus, moving a coordinate between lists takes constant time. Traversing all coordinates with labels
in a set of consecutive layers $[p,q]$ takes
$$
    O\bigl(K+|\cL_{[p,q]}|\bigr)
$$
time.

We describe the operations and show that they preserve the cache
invariant.

\paragraph{$\textsc{Init}()$.}
Set $x_i=s_i=0$ and $\ell(i)=0$ for every $i$, and put all coordinates
in the list for label zero. Initialize the other lists as empty.
The cache invariant holds because $\xx=0$. This takes $O(n)$ time.

\paragraph{$\textsc{Query}(i)$.}
Return
$$
    s_i+\sum_{j:\,\ell(j)\ge\ell(i)}H_{ij}x_j.
$$
By the cache invariant from \Cref{eq:cache_invariant}, this is exactly $(\HH \xx)_i$. We evaluate the sum by
traversing the lists with labels $\ell(i),\dots,K-1$, taking
$O(K+|\cL_{\ge\ell(i)}|)$ time.

\paragraph{$\textsc{SetValue}(i,\xi)$.}
Let $\Delta=\xi-x_i$. For every $j$ with $\ell(j)>\ell(i)$, set
$$
    s_j\gets s_j+H_{ji}\Delta.
$$
Then set $x_i\gets\xi$. These are precisely the caches containing the
contribution of $x_i$: the cache of row $j$ includes it if and only if
$\ell(i)<\ell(j)$. All other caches remain unchanged, including $s_i$,
which does not contain its own coordinate. Thus, the invariant is
preserved. Traversing the relevant lists takes
$O(K+|\cL_{>\ell(i)}|)$ time.

\paragraph{$\textsc{SetLabel}(i,c)$.}
Write $a=\ell(i)$ for the old label. If $c=a$, nothing needs to be done.
Otherwise, we repair the caches before changing the label or moving the
list entry. All label conditions in the following formulas therefore
refer to labels before the call.

First suppose that $c>a$. For every $j\ne i$ with
$a<\ell(j)\le c$, set
$$
    s_j\gets s_j-H_{ji}x_i.
$$
These caches previously contained the contribution of $x_i$, but should
no longer contain it. The cache of row $i$, on the other hand, must now
include the coordinates with labels between $a$ and $c-1$. Set
$$
    s_i\gets s_i+
        \sum_{\substack{j\ne i\\a\le\ell(j)<c}}H_{ij}x_j.
$$

If $c<a$, perform the reverse changes. It is then clear that the cache invariant is preserved for every row. Put $p=\min(a,c)$ and $q=\max(a,c)$. Every coordinate visited by these
repairs belongs to $\cL_{[p,q]}$. We can perform the repairs using a
constant number of traversals of the lists for labels $p,\dots,q$.
Their total cost is $O\bigl(K+|\cL_{[p,q]}|\bigr),$ as desired.

Since initialization establishes the invariant and every operation
preserves it, all queries are exact throughout any sequence of operations.
\end{proof}

\subsubsection{Fast Implementation \& Pseudocode}\label{sec:implementation-pseudocode}
We can now proceed to describe the full algorithm. Let $\mathsf{WS}$ denote the weighted sampler data structure from \Cref{thm:weighted_sampler}, and $\mathsf{RS}$ the
residual sampler data structure from \Cref{thm:residual-sampler}. Let $\RQ$ denote the row-query structure from \Cref{thm:rq}, with matrix $\HH$,
maintaining the vector $f(\zz)$. The weighted sampler stores $(2+|z_i|)^2$, and the
residual sampler follows the same current iterate $\zz$. Remember that we defined the magnitude buckets as
$$
 B_{0}=\{i:0 \leq |z_i|<2\},\qquad
 B_j=\{i:2^j\le|z_i|<2^{j+1}\}\quad(j\ge1).
$$
Similarly, we now additionally define the list of labels $\ell \in \R^n$ from  \Cref{thm:rq} by
\begin{equation}\label{eq:simple-label}
 \ell(i)=
 \begin{cases}
 0,&|z_i|<2,\\
 \lfloor\log_2|z_i|\rfloor,&|z_i|\ge2.
 \end{cases}
\end{equation}
Thus, the coordinates with label $j$
are exactly those in $B_j$. It is equivalent to writing $\ell(i) = \lfloor \log_2 \max\{1, |z_i|\} \rfloor$.

Every coordinate change, including a cleanup shrinkage, goes
through $\textsc{UpdateCoordinate}$. The implementations are simple:
\begin{itemize}
    \item To implement
$\textsc{SampleCoordinate}()$, let $S=\sum_i(2+|z_i|)^2$ and draw
$\pi$ uniformly from $[0,1]$. If $\pi<S/\Lambda$, we return
$\mathsf{WS}.\textsc{Sample}()$, which samples an index $I$ with $\Pr[I = i] = (2+|z_i|)^2 / S$; otherwise, we return
$\mathsf{RS}.\textsc{Sample}(\Lambda-S)$. Thus, each index $i$ is returned with probability
$
    \frac{S}{\Lambda}\frac{(2+|z_i|)^2}{S}
    +\left(1-\frac{S}{\Lambda}\right)
      \frac{r_i^2}{\Lambda-S}
    =\frac{(2+|z_i|)^2+r_i^2}{\Lambda}
    =\frac{w_i}{\Lambda},
$
and $\perp$ is returned with the remaining probability
$1-\sum_i w_i/\Lambda$. 
\item Implementing $\textsc{GetResidual}(i)$ is even easier: as $\RQ.\textsc{Query}(i)$ returns exactly $(\HH f(\zz))_i$, we can simply output
$\RQ.\textsc{Query}(i)+h_i-z_i$. \item Finally,
$\textsc{UpdateCoordinate}(i,z_i')$ updates the value of $z_i$ to $z_i'$, moves $i$ to its (potentially) new bucket, and updates all three data structures accordingly.
\end{itemize}
See \Cref{alg:auxiliary-procedures} for pseudocode.

\begin{algorithm}[h]
\caption{Data Structure Implementations for \Cref{alg:rcmd}}
\label{alg:auxiliary-procedures}
\begin{algorithmic}[1]
\Procedure{InitializeDataStructures}{$\HH, \hh, K$}
    \State $\ell(i)\gets0$ for every $i\in[n]$
    \State $\RQ.\textsc{Init}(\HH,K)$
           \Comment{Initially stores $f(\zz)=0$}
    \State $\mathsf{WS}.\textsc{Init}((4)_{i=1}^n)$ \Comment{As for $\zz = \veczero$, $(2+z_i)^2 = 4$.}
    \State $\mathsf{RS}.\textsc{Init}(\HH,\hh)$
\EndProcedure
\Statex
\Procedure{SampleCoordinate}{}()
    \State $S\gets\mathsf{WS}.\textsc{Sum}()$
           \Comment{$S=\sum_i(2+|z_i|)^2$}
    \State Draw $\pi\sim\mathrm{Unif}[0,1]$
    \If{$\pi<S/\Lambda$}
        \State \Return $\mathsf{WS}.\textsc{Sample}()$
    \Else
        \State \Return $\mathsf{RS}.\textsc{Sample}(\Lambda-S)$
    \EndIf
\EndProcedure
\Statex
\Procedure{GetResidual}{$i$}
    \State \Return $\RQ.\textsc{Query}(i)+h_i-z_i$
\EndProcedure
\Statex
\Procedure{UpdateCoordinate}{$i,z_i'$}
    \If{$|z_i'|<2$}
        \State $j\gets0$
    \Else
        \State $j\gets\lfloor\log_2|z_i'|\rfloor$
    \EndIf
    \State $\RQ.\textsc{SetValue}(i,f(z_i'))$
           \Comment{Use the old label for the value update}
    \State $\mathsf{RS}.\textsc{Update}(i,z_i')$
    \State $\mathsf{WS}.\textsc{Update}(i,(2+|z_i'|)^2)$
    \State $z_i\gets z_i'$
    \If{$j\ne\ell(i)$}
        \State $\RQ.\textsc{SetLabel}(i,j)$
        \State Move $i$ from $B_{\ell(i)}$ to $B_j$
        \State $\ell(i)\gets j$
    \EndIf
\EndProcedure
\end{algorithmic}
\end{algorithm}

\subsubsection{Runtime \& Correctness Analysis of \Cref{alg:rcmd}}\label{sec:implementation-analysis}
We now proceed to analyze \Cref{alg:rcmd} with the implementations from \Cref{alg:auxiliary-procedures}. We show that the expected runtime of it is $O(n^2 \log^4 n)$, and that the $\zz$ output by the algorithm satisfies that $\E{\norm{\HH f(\zz) + \hh - \zz}_{2}} \leq n^{-5}/2.$
We split the analysis into different parts. 

\paragraph{(a) Clean-Up Calls.}
Consider a call to \textsc{Cleanup} in iteration $k$, and let $C_k$
denote the number of coordinate shrinkages it performs, counting
multiplicity. We first account only for the cleanup bookkeeping;
the calls to the sampling and row-query data structures are accounted
for separately below.

Finding the largest violated bucket takes $O(\log n)$ time.
Every processed bucket is nonempty and causes at least one coordinate
shrinkage, so there are at most $C_k$ processed buckets. Including the initial scan, the bookkeeping cost of this cleanup call is therefore $O(\log n + C_k \log n)$. By \eqref{eq:cleanup-budget}, we have combined over all iterations of the algorithm:
\begin{align*}
    \E{\sum_{k=0}^{L-1}C_k}\le O(n).
\end{align*}
Consequently, the total expected cleanup bookkeeping is $O(L \log n + n\log n) = O(n^2 \log^2 n)$. Moreover, since
each iteration of the algorithm performs at most one dual step, the total number of coordinate changes, including cleanup, is at most $L+\sum_k C_k$. We will use this count to bound the data-structure
updates below.

\paragraph{(b) Sampling the Random Variables.}
We next account for all work performed by the weighted and residual
samplers, including their initialization and the updates caused by
cleanup.

\begin{lemma}[Total sampling work]\label{lma:simple-sampling}
The total expected work of initializing, querying, and updating
$\mathsf{WS}$ and $\mathsf{RS}$ over the full algorithm is $O\bigl(L\log^3 n\bigr) = O(n^2 \log^4 n)$.
\end{lemma}

\begin{proof}
As before, let $C=\sum_{k=0}^{L-1}C_k$ be the total number of calls to $\textsc{UpdateCoordinate}()$ performed by Cleanup. We have already seen that $\E C=O(n)$, so that we can bound the expected number of calls to $\textsc{UpdateCoordinate}()$ over the entire algorithm by $O(L)$. 

By \Cref{thm:weighted_sampler,thm:residual-sampler}, initializing both data structures $\mathsf{WS}, \mathsf{RS}$ takes $O(n^2\log^4 n)$ time. For the weighted sampler, there are exactly $L$ calls to $\mathsf{WS}.\textsc{Sum}$ and at most
$L$ calls to $\mathsf{WS}.\textsc{Sample}$, taking total time $O(L\log n)$. Its updates, including those caused by cleanup, take expected time
$$
    O((L+\E C)\log n)=O((L+n)\log n).
$$

We next bound the residual-sampler queries. At iteration $k$, let
$S_k=\sum_i(2+|z_{k,i}|)^2$. The call
$\mathsf{RS}.\textsc{Sample}(\Lambda-S_k)$ is made with probability $1-S_k/\Lambda$. By \Cref{lma:iterate-bounds}, $\Lambda-S_k\ge4\norm{\rr_k}_2^2$, so \Cref{thm:residual-sampler} applies, and its conditional
expected contribution to the work in that iteration is
$$
    O\left(
        \left(1-\frac{S_k}{\Lambda}\right)
        \left(1+n\log^4 n\,
                    \frac{\norm{\rr_k}_2^2}{\Lambda-S_k}\right)
      \right)
    \le
    O\left(1+n\log^4 n\,\frac{\norm{\rr_k}_2^2}{\Lambda}\right).
$$
Summing over all iterations and applying
\eqref{eq:residual-budget} gives total expected query work
$$
    O\left(L+n\log^4 n\,
          \E{\sum_{k=0}^{L-1}\frac{\norm{\rr_k}_2^2}{\Lambda}}
      \right)
    =O(L+n^2\log^4 n).
$$

Finally, the residual sampler receives at most $L+C$ coordinate
updates. Their total expected cost is
$$
    O((L+\E C)\log^3 n)=O((L+n)\log^3 n).
$$
Adding initialization, queries, and updates proves the claim.
\end{proof}

\paragraph{(c) Row queries and updates.}
It remains to bound the total amount of work performed by the row query data structure $\mathsf{RQ}$. A selected dual step makes
one row query, one value update, and at most one label update. We first
show that the label changes by at most one level, then bound the cost of
all three operations together. The selection probabilities will pay for
this cost separately in each iteration.

Before analyzing the runtime, we need the following auxiliary lemma. It shows that a single coordinate descent step changes the relative magnitude of $|z_i|$ by only a small amount.
\begin{lemma}\label{lma:simple-movement}
For every coordinate step performed in Line~\ref{line:coordinate-step} of \Cref{alg:rcmd},
\begin{equation}\label{eq:simple-movement}
    |z_i'-z_i|\le\frac18(2+|z_i|).
\end{equation}
Consequently, the labels in \eqref{eq:simple-label} satisfy
$|\ell'(i)-\ell(i)|\le1$.
\end{lemma}

\begin{proof}
Put $u_i=2+|z_i|$. By \Cref{lma:coordinate-step}, $\psi$ is
$1/(2u_i^2)$-strongly convex between $z_i$ and $z_i'$. Thus,
$$
    \frac{|z_i'-z_i|}{2u_i^2}
    \le|\psi'(\hat z_i)-\psi'(z_i)|
    =\frac{|r_i|}{8w_i}.
$$
Since $w_i=u_i^2+r_i^2\ge2u_i|r_i|$, we obtain
$$
    |z_i'-z_i|
    \le\frac{u_i^2|r_i|}{4w_i}
    \le\frac{u_i}{8}.
$$

If $|z_i|\ge1$, then $u_i\le3|z_i|$, giving
$$
    \frac58|z_i|\le|z_i'|\le\frac{11}{8}|z_i|.
$$
Hence its magnitude changes by less than a factor of two in either
direction, and its label changes by at most one.
If $|z_i|<1$, then $|z_i'|<1+3/8<2$, so its label remains zero.
\end{proof}

Next, we bound the total number of coordinates that are contained in buckets that are relevant to the work performed by a label change of coordinate $i$.

\begin{lemma}\label{lma:simple-row-cost}
At any point during the algorithm, the row query for a selected coordinate $i$, its row-query value update, and its label repair (performed in Line~\ref{line:get-residual} and Line~\ref{line:update-coordinate}) together take time
$$
 O\left(\log n+\frac n{\max(1,|z_i|)}\right).
$$
Furthermore, at any time during cleanup, a row-query value update and label repair cost $O(n)$ per coordinate.
\end{lemma}

\begin{proof}
For every $s\ge1$, the cleanup invariant from \Cref{lma:iterate-bounds} gives
\begin{equation}\label{eq:simple-tail}
 |\{q:|z_q|\ge s\}|
 \le\sum_{j\ge\lfloor\log_2s\rfloor}160n\,2^{-j}
 \le\frac{640n}{s}.
\end{equation}
Let $j=\ell(i)$. For $j\ge1$, the coordinates in $\mathcal L_{\ge j}$
have magnitude at least $2^j$, while $\max(1,|z_i|)<2^{j+1}$. Hence
$$
 |\mathcal L_{\ge j}|\le\frac{640n}{2^j}
 \le\frac{1280n}{\max(1,|z_i|)}.
$$
For $j=0$, we can use $|\mathcal L_{\ge0}|=n$ and $\max(1,|z_i|)<2$. The query and value-update costs now follow directly from the guarantees of \Cref{thm:rq}.

By \Cref{lma:simple-movement}, the new label, call it $\ell'(i)$, satisfies $|\ell'(i)-\ell(i)|\le1$.
The label update touches only $\mathcal L_{[\min(\ell(i),\ell'(i)),\max(\ell(i),\ell'(i))]}$, which is contained in
$\mathcal L_{\ge\max(0,\ell(i)-1)}$. For $j\ge2$, \eqref{eq:simple-tail}
bounds this size as 
$$
 |\mathcal L_{\ge\max(0,j-1)}| \leq \frac{640n}{2^{j-1}}\le\frac{2560n}{\max(1,|z_i|)}.
$$
For $j\le1$, the trivial bound $n$ suffices, since $\max(1,|z_i|)<4$.
The label-update cost is therefore also $O(\log n+n/\max(1,|z_i|))$.

During cleanup, we resort to directly bounding the cost of each operation by $O(\log n+n)=O(n)$ by \Cref{thm:rq}.
\end{proof}

\begin{lemma}\label{lma:simple-total-rows}
Along the execution of \Cref{alg:rcmd}, all row queries, row-query value
updates, and label repairs, including those during cleanup, take total
expected time $O(L \log n) = O(n^2 \log^2 n).$
\end{lemma}

\begin{proof}
Initializing $\RQ$ takes $O(n)$ time. First consider the actual mirror descent update performed in Line~\ref{line:coordinate-step} of \Cref{alg:rcmd}, and write $u_i = 2+|z_i|$. By \Cref{lma:simple-row-cost}, the
conditional expected cost in one iteration is at most
$$
 \sum_{i=1}^n\frac{u_i^2+r_i^2}{\Lambda}
 O\left(\log n + \frac n{\max(1,|z_i|)}\right).
$$
As $\sum_i(u_i^2+r_i^2)\le\Lambda$, we can bound the first term by $O(\log n)$. For the second term, note that
$$
 \frac{u_i^2}{\max(1,|z_i|)}\le9\max(1,|z_i|)\le9(1+|z_i|).
$$
By the $\ell_1$ bound in \Cref{lma:iterate-bounds},
$\sum_{i=1}^n|z_i|=O(n \log n)$. Since $\Lambda=\Theta(n^2)$,
$$
 \frac n\Lambda\sum_{i=1}^n\frac{u_i^2}{\max(1,|z_i|)}
 =O\left(\frac n\Lambda(n+\|\zz\|_1)\right)=O(\log n).
$$
Furthermore,
$$
 \frac n\Lambda\sum_{i=1}^n\frac{r_i^2}{\max(1,|z_i|)}
 \le\frac n\Lambda\|\rr\|_2^2.
$$
Consequently, summing over all $L$ iterations of the algorithm gives expected total cost
$$
 O\left(L \log n+n\,\mathbb E\sum_{k=0}^{L-1}
                  \frac{\|\rr_k\|_2^2}{\Lambda}\right)
 =O(L\log n+n^2),
$$
where we used the bound on the residual norms from \eqref{eq:residual-budget}.

It remains to deal with the updates performed by cleanup. \Cref{lma:simple-row-cost} gives $O(n)$ work per coordinate shrinkage. By \eqref{eq:cleanup-budget}, the expected number of these
shrinkages is $O(n)$, so their total expected cost is $O(n^2)$. This includes their label repairs and completes the proof.
\end{proof}
\subsubsection{Proof of \Cref{thm:fast_fix_point}}
We can now prove our main theorem without much difficulty.
\begin{proof}[Proof of \Cref{thm:fast_fix_point}]
We assume $n \geq 100$, as for smaller values of $n$ we can implement the naive fixed-point iteration without changing asymptotic runtime. By the adaptive correctness guarantee of the residual sampler from \Cref{thm:residual-sampler}, the output of our algorithm  satisfies the ideal algorithm's expected residual bound given in \Cref{thm:rcmd-convergence}, apart from the failure probability of \Cref{thm:residual-sampler}.

Cleanup ensures that $\norm{\zz}_2\le512n$ and
$\norm{\HH f(\zz)+\hh-\zz}_2\le1025n$ for any sequence of selected
coordinates, including when the sampler fails. Consequently,
$$
    \E{\norm{\HH f(\zz)+\hh-\zz}_2}
    \le\frac{n^{-5}}4+1025n\cdot n^{-10}
    \le\frac{n^{-5}}2,
$$
where the last inequality holds for $n\ge100$.

By Markov's inequality, the probability that the output has
residual larger than $n^{-5}$ is at most $1/2$. After each run,
we therefore compute $\HH f(\zz)+\hh-\zz$ explicitly and return $\zz$ only
if its residual norm is at most $n^{-5}$. Otherwise, we restart
with fresh independent randomness. 

The preceding runtime analysis, including  \Cref{lma:simple-sampling,lma:simple-total-rows} shows that, outside the sampler's failure
event, the expected running time is $O(n^2\log^4 n)$. We also cap each
run at $O(n^3)$ operations, restarting if this cap is reached. Since the sampler fails with probability at most $n^{-10}$, the expected
time per run is at most $O(n^2\log^4 n)+O(n^5)\cdot n^{-10}
=O(n^2\log^4 n).$ By Markov's inequality, the probability of reaching the time cap
outside the failure event is $O(\log^4 n/n)$. Thus, each run still
succeeds with constant probability, and the expected number of runs
is $O(1)$. The verification takes $O(n^2)$ time per run. Thus the total
expected running time remains $O(n^2\log^4 n)$. The cap at $O(n^3)$ many operations also makes sure that we do not exceed the operation limit of \Cref{thm:residual-sampler}.

Every returned point satisfies $\norm{\HH f(\zz) + \hh - \zz}_2 \leq n^{-5}$, and the bound $\norm{\zz}_2\le512n$ follows from cleanup (\Cref{alg:cleanup}, \Cref{lma:iterate-bounds}).
\end{proof}

\section*{AI Disclosure}
The initial result was obtained by OpenAI's GPT-6 Astra Pro in response to the authors' suggestion to use iterative methods to implement each IPM step more efficiently. The authors subsequently simplified and verified all the proofs, and rewrote the manuscript. The authors take full responsibility for the content and correctness of the paper.

\newpage
\printbibliography 
\newpage
\appendix
\crefalias{section}{appendix}
\section{Appendix: Proof of \Cref{thm:residual-sampler}}\label{app:residual-sampler}

We now prove \Cref{thm:residual-sampler}. Throughout, we write $\vv=f(\zz)$ for the current transformed vector, $\rr=\HH\vv+\hh-\zz$ for the current residual, and $E=\norm{\rr}_2^2$. To keep the exposition simple, we assume that $n$ is a power of two, which only changes running time by constant factors.

\paragraph{Outline.}
We construct a balanced binary tree such that the coordinates correspond with the leaves, and every internal node of the tree corresponds to an interval $J\subseteq[n]$. If we knew the norm $\norm{\rr_J}_2^2$ of every node of the tree, we could sample exactly: start at the root, and from a node $J$ with children $J_1,J_2$ move to $J_q$ with probability $\norm{\rr_{J_q}}_2^2/\norm{\rr_J}_2^2$. The probabilities along the path to coordinate $i$ telescope to $r_i^2/E$.

The issue is that computing these energies exactly would cost $\Otil(n^2)$ time. Thus, we instead estimate them, and correct the error by an additional rejection sampling step. For a Gaussian matrix $\GG$ with $k=\Otil(1)$ rows, the Johnson--Lindenstrauss lemma gives $\norm{\GG_{:,J}\rr_J}_2^2\approx k\norm{\rr_J}_2^2$ with high probability. Moreover, since $\rr_J=\HH_{J,:}\vv+\hh_J-\zz_J$ is linear in $(\zz,\vv)$, we can precompute the $k\times n$ matrix $\MM_J=\GG_{:,J}\HH_{J,:}$ and then evaluate the sketch of any node in $O(kn)$ time. A walk down the tree therefore costs $\Otil(n)$, and it returns coordinate $i$ with probability within a constant factor of $r_i^2/E$, provided each estimate is accurate up to a factor $1\pm O(1/\log n)$. Sketch-based samplers of this type appear in previous fast LP algorithms; see, e.g., \cite[Lemma~B.3]{mdp}.

We need two further ingredients. First, our analysis requires \emph{exact} probabilities, and the answers must not reveal the sketch, since future updates may depend on them. As in~\cite{talldenseLP}, we use the sketch only to \emph{propose} a coordinate, and decide with an exact, independent computation. We do this by recording the exact probability $\pi_i$ with which the walk proposed coordinate $i$. We then compute $r_i$ exactly in $O(n)$ time, and accept with probability proportional to $r_i^2/\pi_i$. This rejection step cancels all sketching errors, so the answer has exactly the desired distribution, independently of $\GG$. Second, a walk costs $\Otil(n)$ time, but a query $\textsc{Sample}(U)$ only asks for a coordinate with total probability $E/U$, which is often tiny. We therefore maintain the sketch of the root, which gives an estimate $\widetilde E\approx E$, and only start a walk with probability $2\widetilde E/U$; in the other case, we return the symbol $\perp$.

We use the following standard concentration bound for Gaussian sketches.

\begin{lemma}[\cite{Johnson1984ExtensionsOL,dasgupta2003elementary}]\label{lma:rs-gaussian}
Let $\GG\in\R^{k\times m}$ have independent standard Gaussian entries, and let $0<\alpha\le1/2$. For every fixed $\aa\in\R^m$,
$$
    \Pr\Big[\big|\norm{\GG\aa}_2^2-k\norm{\aa}_2^2\big|>\alpha k\norm{\aa}_2^2\Big]\le2e^{-k\alpha^2/8}.
$$
\end{lemma}

\paragraph{Parameters and indexing.}
Let $D=\log_2n$ and $\alpha=1/(8D)$, and let $k=2^\kappa$ be the smallest power of two with $k\ge2^{13}D^3$, so that $k=O(\log^3n)$. We assume $n\ge k$; for smaller $n$, one can simply maintain $\rr$ explicitly. For every level $\ell\in\{\kappa,\dots,D\}$ and every $j\in\{1,\dots,n/2^\ell\}$, let
$$
    S_{\ell,j}=\{(j-1)2^\ell+1,\dots,j\,2^\ell\}
$$
be the $j$-th interval of length $2^\ell$. These intervals are the nodes of a balanced binary tree: the root is $S_{D,1}=[n]$, the children of $S_{\ell,j}$ are $S_{\ell-1,2j-1}$ and $S_{\ell-1,2j}$, and the leaves are the $n/k$ blocks $S_{\kappa,j}$ of $k$ consecutive coordinates. The tree has fewer than $2n/k$ nodes and depth $D-\kappa\le D$. We sometimes write $J$ for a node $S_{\ell,j}$.

\subsection{The data structure}

Upon initialization, the data structure draws a single matrix $\GG\in\R^{k\times n}$ with independent standard Gaussian entries, and for every node $S_{\ell,j}$ it stores the static matrices and vectors:
$$
    \MM_{\ell,j}=\GG_{:,S_{\ell,j}}\HH_{S_{\ell,j},:}\in\R^{k\times n},\qquad \gg_{\ell,j}=\GG_{:,S_{\ell,j}}\hh_{S_{\ell,j}}\in\R^k .
$$
Since $S_{\ell,j}$ is the disjoint union of its two children, the tables of an internal node are the sums of the tables of its children, so they can be computed bottom-up. With these tables, the sketch of a node at the current state can be evaluated in $O(kn)$ time as
\begin{equation}\label{eq:rs-node-sketch}
    \yy_{\ell,j}=\GG_{:,S_{\ell,j}}\rr_{S_{\ell,j}}=\MM_{\ell,j}\vv+\gg_{\ell,j}-\GG_{:,S_{\ell,j}}\zz_{S_{\ell,j}} .
\end{equation}
We generally do not maintain all these sketches at all times, but only compute them on demand. The only sketch that is kept up to date is the one of the root, $\yy=\yy_{D,1}=\GG\rr$. If an update sets $z_i$ to $z_i'$, let $\Delta z=z_i'-z_i$ and $\Delta v=f(z_i')-v_i$. The residual then changes by $\HH_{:,i}\Delta v-\ee_i\Delta z$, so $\yy$ changes by $(\MM_{D,1})_{:,i}\Delta v-\GG_{:,i}\Delta z$, which takes $O(k)$ time to compute. The root sketch yields the energy estimate
$$
    \widetilde E=\frac{\norm{\yy}_2^2}{k(1-\alpha)} .
$$
The full data structure is given in \Cref{alg:residual-sampler}. Whenever a denominator in $\textsc{Sample}$ is zero, the query returns $\textsc{Fail}$; similarly, we return $\textsc{Fail}$ if there is a probability estimate larger than one. These correspond to the low probability event that the data structure fails. 

\begin{algorithm}[h]
\caption{Residual Sampler}\label{alg:residual-sampler}
\begin{algorithmic}[1]
\Procedure{Init}{$\HH,\hh$}
    \State Draw $\GG\in\R^{k\times n}$ with independent standard Gaussian entries
    \For{$j=1,\dots,n/k$} \Comment{leaves}
        \State $\MM_{\kappa,j}\gets\GG_{:,S_{\kappa,j}}\HH_{S_{\kappa,j},:}$;\quad $\gg_{\kappa,j}\gets\GG_{:,S_{\kappa,j}}\hh_{S_{\kappa,j}}$
    \EndFor
    \For{$\ell=\kappa+1,\dots,D$}
        \For{$j=1,\dots,n/2^\ell$} \Comment{internal nodes, bottom-up}
            \State $\MM_{\ell,j}\gets\MM_{\ell-1,2j-1}+\MM_{\ell-1,2j}$;\quad $\gg_{\ell,j}\gets\gg_{\ell-1,2j-1}+\gg_{\ell-1,2j}$
        \EndFor
    \EndFor
    \State $\zz\gets0$;\quad $\vv\gets0$;\quad $\yy\gets\gg_{D,1}$
\EndProcedure
\Statex
\Procedure{Update}{$i,z_i'$}
    \State $\yy\gets\yy+(\MM_{D,1})_{:,i}\,(f(z_i')-v_i)-\GG_{:,i}\,(z_i'-z_i)$
    \State $z_i\gets z_i'$;\quad $v_i\gets f(z_i')$
\EndProcedure
\Statex
\Procedure{Sample}{$U$}
    \State $\widetilde E\gets\norm{\yy}_2^2/(k(1-\alpha))$
    \If{$2\widetilde E>U$} \Return $\textsc{Fail}$ \EndIf
    \State With probability $1-2\widetilde E/U$, \Return $\perp$ \Comment{early rejection step}
    \State $(\ell,j)\gets(D,1)$;\quad $\pi\gets1$
    \While{$\ell>\kappa$} \Comment{walk down the tree}
        \State $a_1\gets\norm{\yy_{\ell-1,2j-1}}_2^2$ and $a_2\gets\norm{\yy_{\ell-1,2j}}_2^2$, computed via \eqref{eq:rs-node-sketch}
        \If{$a_1+a_2=0$} \Return $\textsc{Fail}$ \EndIf
        \State Pick $q\in\{1,2\}$ with probability $a_q/(a_1+a_2)$;\quad $\pi\gets\pi\cdot a_q/(a_1+a_2)$
        \State $(\ell,j)\gets(\ell-1,\,2j-2+q)$
    \EndWhile
    \State Compute $r_s=(\HH\vv)_s+h_s-z_s$ exactly for every $s\in S_{\kappa,j}$
    \If{$\sum_{s\in S_{\kappa,j}}r_s^2=0$} \Return $\textsc{Fail}$ \EndIf
    \State Pick $i\in S_{\kappa,j}$ with probability $r_i^2/\sum_{s\in S_{\kappa,j}}r_s^2$;\quad $\pi\gets\pi\cdot r_i^2/\sum_{s\in S_{\kappa,j}}r_s^2$
    \If{$r_i^2>2\widetilde E\pi$} \Return $\textsc{Fail}$ \EndIf
    \State \Return $i$ with probability $r_i^2/(2\widetilde E\pi)$, and $\perp$ otherwise \Comment{rejection}
\EndProcedure
\end{algorithmic}
\end{algorithm}

Fix $\GG$ and the current state. Every coordinate $i$ lies in exactly one leaf $S_{\kappa,j}$, and there is exactly one root-to-leaf path to it. Hence the walk proposes $i$ with probability exactly equal to the product of the branching probabilities along this path and the final probability inside the leaf, which is the value $\pi=\pi_i$ that the walk records. This holds no matter how accurate the sketches are.

\subsection{Correctness}

We call a residual $\rr$ \emph{accurate} for $\GG$ if
\begin{equation}\label{eq:rs-accurate}
    (1-\alpha)k\norm{\rr_J}_2^2\le\norm{\GG_{:,J}\rr_J}_2^2\le(1+\alpha)k\norm{\rr_J}_2^2\qquad\text{for every node $J$ of the tree.}
\end{equation}
The next lemma shows that a fixed residual is accurate with high probability, and that at accurate residuals both the estimate $\widetilde E$ and the proposal probabilities $\pi_i$ are correct up to a factor of two.

\begin{lemma}[Accurate sketches]\label{lma:rs-accurate}
For every fixed residual $\rr$, chosen independently of $\GG$, the probability that $\rr$ is not accurate for $\GG$ is at most $n^{-14}$. Moreover, if $\rr$ is accurate for $\GG$, then $E\le\widetilde E\le2E$, and if additionally $E>0$, then
$$
    \frac{r_i^2}{2E}\le\pi_i\le\frac{2r_i^2}{E}\qquad\text{for every }i\in[n].
$$
\end{lemma}

\begin{proof}
By \Cref{lma:rs-gaussian}, a fixed node violates \eqref{eq:rs-accurate} with probability at most $2e^{-k\alpha^2/8}\le2e^{-16D}\le2n^{-16}$, since $k\alpha^2/8\ge2^{13}D^3/(2^9D^2)=16D$. A union bound over the fewer than $2n/k\le n$ nodes gives failure probability at most $2n^{-15}\le n^{-14}$.

Now let $\rr$ be accurate. Applying \eqref{eq:rs-accurate} to the root gives $(1-\alpha)kE\le\norm{\yy}_2^2\le(1+\alpha)kE$, and hence $E\le\widetilde E\le\frac{1+\alpha}{1-\alpha}E\le2E$.

Suppose $E>0$ and $r_i\ne0$. A child with zero energy has a zero sketch by \eqref{eq:rs-accurate}, so the walk never enters it, and all denominators along the path to $i$ are positive. Compare the walk with the ideal walk that uses exact energies, which proposes $i$ with probability $r_i^2/E$. At every branching step, both the numerator $a_q$ and the denominator $a_1+a_2$ are within a factor $1\pm\alpha$ of $k$ times their exact counterparts. So the ratio of the actual to the ideal branching probability lies in $[\frac{1-\alpha}{1+\alpha},\frac{1+\alpha}{1-\alpha}]$. The final choice inside the block is exact. Since there are at most $D$ branching steps and $\log\frac{1+\alpha}{1-\alpha}\le3\alpha$, we get
$$
    \frac{\pi_i}{r_i^2/E}\in\big[e^{-3\alpha D},e^{3\alpha D}\big]=\big[e^{-3/8},e^{3/8}\big]\subseteq\big[\tfrac12,2\big].
$$
Finally, if $r_i=0$, then $i$ is never chosen inside its block.
\end{proof}

The rejection step now turns these approximate proposals into an exact sample.

\begin{lemma}[Exact sampling]\label{lma:rs-exact}
Fix $\GG$, and suppose that the current residual $\rr$ is accurate for $\GG$ and that $U\ge4E$. Then $\textsc{Sample}(U)$ returns coordinate $i$ with probability exactly $r_i^2/U$, and $\perp$ with the remaining probability $1-E/U$. In particular, the distribution of the answer does not depend on $\GG$.
\end{lemma}

\begin{proof}
If $E=0$, then $\yy=\GG\rr=0$, so $\widetilde E=0$ and the early rejection step returns $\perp$. Otherwise, \Cref{lma:rs-accurate} gives $E\le\widetilde E\le2E$, so the early rejection step passes with probability $2\widetilde E/U\le4E/U\le1$. For $r_i\ne0$, \Cref{lma:rs-accurate} also gives $2\widetilde E\pi_i\ge2E\cdot r_i^2/(2E)=r_i^2$, so the acceptance probability $r_i^2/(2\widetilde E\pi_i)$ is at most one. Therefore
$$
    \Pr[\text{return }i]=\frac{2\widetilde E}{U}\cdot\pi_i\cdot\frac{r_i^2}{2\widetilde E\pi_i}=\frac{r_i^2}{U}.
$$
Coordinates with $r_i=0$ are never proposed, and summing over all $i$ gives the probability of $\perp$.
\end{proof}

\paragraph{Adaptive adversaries.}
\Cref{lma:rs-accurate} only applies to residuals that do not depend on $\GG$. The residuals queried by the caller, however, depend on earlier answers, which were computed using $\GG$. To handle this, we couple the data structure with an \emph{independent sampler}: a sampler that answers every query $\textsc{Sample}(U)$ by returning $i$ with probability exactly $r_i^2/U$, and $\perp$ otherwise, using fresh randomness and never looking at $\GG$.

\begin{lemma}[Adaptive correctness]\label{lma:rs-adaptive}
Consider any adaptive adversary that issues at most $n^3$ operations, where each query satisfies $U\ge4\norm{\rr}_2^2$, and where each operation may depend on all previous answers. Then the data structure and the independent sampler can be coupled such that, with probability at least $1-n^{-10}$, they return the same answer to every query.
\end{lemma}

\begin{proof}
The proof is by a standard coupling argument. First, run the calls from the adversary against the independent sampler. Since this sampler never uses $\GG$, the resulting sequence of queried residuals is independent of $\GG$. Conditioned on this run, each of the at most $n^3$ queried residuals is therefore a fixed vector, and by \Cref{lma:rs-accurate} and a union bound, all of them are accurate for $\GG$ with probability at least $1-n^3\cdot n^{-14}\ge1-n^{-10}$.

Now run the actual data structure against the same adversary, query by query. As long as both runs have returned the same answers, the adversary issues the same operations in both runs, so the queried residuals agree. If the current residual is accurate, then by \Cref{lma:rs-exact} the answer of the data structure has exactly the same distribution as the answer of the independent sampler. We may therefore take the answer of the independent sampler, and draw the internal random choices of the data structure conditioned on producing this answer; this does not change the distribution of the data structure. Once a residual is not accurate, we run the data structure with fresh randomness. By induction, the two runs return the same answers whenever all residuals of the first run are accurate, which happens with probability at least $1-n^{-10}$.
\end{proof}

\subsection{Running time}

\paragraph{Initialization.}
For a leaf block $J$, computing $\MM_J=\GG_{:,J}\HH_{J,:}$ takes $O(k^2n)$ time, so all $n/k$ leaves take $O(kn^2)$ time. Each of the fewer than $n/k$ internal nodes adds two $k\times n$ matrices, which takes $O(n^2)$ time in total. Initialization thus takes $O(kn^2)=O(n^2\log^3n)$ time.

\paragraph{Updates.}
An update changes one entry of $\zz$ and of $\vv$ and adds two vectors of length $k$ to $\yy$, so it takes $O(k)=O(\log^3n)$ time.

\paragraph{Queries.}
A walk evaluates two node sketches on each of at most $D$ levels, each in $O(kn)$ time by \eqref{eq:rs-node-sketch}, and computes the at most $k$ residual entries of the final block in $O(kn)$ time. A walk thus takes $O(knD)=O(n\log^4n)$ time, deterministically. If the current residual is accurate, the early rejection step passes with probability $2\widetilde E/U\le4E/U$, so the expected time of the query is $O(n\log^4n\cdot\norm{\rr}_2^2/U)$. By \Cref{lma:rs-adaptive}, a residual that is not accurate occurs only with probability at most $n^{-10}$ over all at most $n^3$ operations, and each query costs at most $O(n\log^4n)$ time. Such residuals therefore add at most $n^{-10}\cdot n^3\cdot O(n\log^4n)=o(1)$ to the total expected running time.

This completes the proof of \Cref{thm:residual-sampler}.

\section{Appendix: IPM Reduction}\label{appendix:IPMreduction}
Here we state a standard initialization reduction~\cite{yetoddmizuno} to an auxiliary LP with an explicitly known approximately central primal--dual point. The version below is essentially
\cite[Lemma~A.6 of the arXiv version]{cohen2021solving}.\begin{lemma}[Initialization reduction {\cite[Lemma~A.6]{cohen2021solving}}]
\label{lma:initialization}
Let $\AA\in\R^{d\times n}$, $\bb\in\R^d$, and $\cc\in\R^n$.
Suppose that the feasible region
$$
    \{\xx\in\R^n:\AA\xx=\bb,\ \xx\ge0\}
$$
is nonempty, and that every feasible point satisfies
$\norm{\xx}_\infty\le R$, for a given $R>0$.
Let $C>0$ satisfy $\norm{\cc}_\infty\le C$.

For every $0<\delta\le1/100$, consider the auxiliary LP
$$
    \min_{\widetilde{\AA}\widetilde{\xx}
          =\widetilde{\bb},\ \widetilde{\xx}\ge0}
        \widetilde{\cc}^{\top}\widetilde{\xx},
$$
where
$$
    \widetilde{\AA}
    =
    \begin{pmatrix}
        \AA & \veczero & \bb/R-\AA\vecone\\
        \vecone^\top & 1 & 0
    \end{pmatrix}
    \in\R^{(d+1)\times(n+2)},
    \qquad
    \widetilde{\bb}
    =
    \begin{pmatrix}
        \bb/R\\
        n+1
    \end{pmatrix},
    \qquad
    \widetilde{\cc}
    =
    \begin{pmatrix}
        \delta\cc/C\\
        0\\
        1
    \end{pmatrix}.
$$
Then the following hold.
\begin{enumerate}
    \item The vectors
    $$
        \widetilde{\xx}^{(0)}
        =
        \begin{pmatrix}
            \vecone\\1\\1
        \end{pmatrix},
        \qquad
        \widetilde{\yy}^{(0)}
        =
        \begin{pmatrix}
            \veczero\\-1
        \end{pmatrix},
        \qquad
        \widetilde{\ss}^{(0)}
        =
        \begin{pmatrix}
            \vecone+\delta\cc/C\\1\\1
        \end{pmatrix}
    $$
    form a strictly feasible primal--dual point of the auxiliary LP.
    Moreover,
    $$
        1-\delta
        \le\widetilde{x}^{(0)}_i\widetilde{s}^{(0)}_i
        \le1+\delta
        \qquad\text{for every }i\in[n+2].
    $$
    In particular, setting $\tau_0=1+\delta$, we have
    $$
        0.98\tau_0
        \le\widetilde{x}^{(0)}_i\widetilde{s}^{(0)}_i
        \le\tau_0.
    $$

    \item Let
    $(\widetilde{\xx},\widetilde{\yy},\widetilde{\ss})$
    be any feasible primal--dual point of the auxiliary LP with
    duality gap
    $$
        \widetilde{\xx}^{\top}\widetilde{\ss}\le\delta^2.
    $$
    Then the vector
    $$
        \hat\xx=R\widetilde{\xx}_{1:n},
    $$
    where $\widetilde{\xx}_{1:n}$ denotes the first $n$ coordinates
    of $\widetilde{\xx}$, satisfies $\hat\xx\ge0$,
    $$
        \cc^\top\hat\xx
        \le
        \min_{\AA\xx=\bb,\ \xx\ge0}\cc^\top\xx
        +\delta RC,
    $$
    and
    $$
        \norm{\AA\hat\xx-\bb}_1
        \le4n\delta\left(
            R\sum_{i,j}|A_{ij}|+\norm{\bb}_1
        \right).
    $$
\end{enumerate}
If $\AA$ has full row rank, then $\widetilde{\AA}$ also has full
row rank. Constructing the auxiliary LP and its initial point takes
$O(\operatorname{nnz}(\AA)+d+n)$ time, and recovering $\hat\xx$
takes $O(n)$ time.
\end{lemma}

\end{document}